# Extended Coherent Integration for GNSS Signal Acquisition Under Unknown Sign Transitions via Recursive Gray-Code Multi-Hypothesis

Jérôme Leclère, Rajnesh Joshi, Thyagaraja Marathe, Tyler G. R. Reid
Xona Space Systems, Montreal, Canada. {firstname}@xonaspace.com

## ABSTRACT

Long coherent integration is an efficient way to increase global navigation satellite system (GNSS) acquisition sensitivity, but secondary-code or data sign transitions complicate coherent integration beyond one primary-code period. Multi-hypothesis (MH) integration handles the uncertainty caused by secondary-code or data sign transitions by testing sign combinations over $N_C$ consecutive primary-code periods. Its nominal search space contains $2^{N_C-1}$ hypotheses and is therefore usually considered practical only for short coherent spans. This paper revisits that interpretation for deterministic secondary codes. Only sign patterns that occur as secondary-code subsequences are physically realizable, and the realizable set becomes sparse and ultimately saturates at the number of secondary-code phases. The proposed method recursively evaluates these hypotheses, ordering them to reduce the sign changes between successive coherent correlation results. After an initial transition region, the operation count grows approximately linearly with coherent integration length, and remains substantially below typical secondary-code correlation implementation. The method is particularly attractive for signals with long primary-code periods such as GPS L1C, BeiDou B1C, and Galileo E1, where long coherent integration is possible with small $N_C$, and for higher-power signals, such as Xona Pulsar X1 and X5, which achieve comparable or improved acquisition sensitivity with substantially shorter integration times. The work also relates the proposed recursion to earlier Gray-code MH processing and recursive secondary-code correlation, and clarifies a separable non-coherent extension.

## 1. INTRODUCTION

Modern GNSS signals commonly include pilot components without navigation data. These pilot components facilitate long coherent integration, but they often use a tiered spreading structure in which a secondary code changes the sign of successive primary-code periods (Borio et al., 2010; Leclère et al., 2017a). If the secondary-code phase is unknown at the start of acquisition, then coherent integration beyond one primary-code period must account for unknown sign transitions.

Several approaches have been proposed to address the challenges introduced by secondary-code sign transitions. A first line of research focused on efficient primary-code acquisition in the presence of such transitions. Foucras et al. (2012) proposed an improved double-block zero-padding method for Galileo E1 OS acquisition, while Leclère et al. (2014, 2015) developed modified FFT-based parallel code-phase search architectures to reduce computational and memory requirements. More recently, Svatoň et al. (2020) proposed a modified single-block zero-padding partial-correlation method to avoid distortions of the cross-ambiguity function while supporting coherent processing across secondary-code transitions. These approaches primarily address the generation of primary-code correlation results and are complementary to the subsequent coherent integration considered in this work.

Another line of research investigated multi-hypothesis (MH) processing to extend coherent integration beyond one primary-code period without prior secondary-code synchronization. Corazza et al. (2007) reduced the computational complexity by reusing partial correlation sums through a binary-tree structure, while Borio (2011) proposed transform-based approaches based on m-sequences and secondary-code constraints. Van der Merwe et al. (2021) proposed a modified linear feedback shift register (LFSR) sequence enabling the evaluation of multiple hypotheses through FFT-based correlation. Wang et al. (2014) introduced Gray-code ordering for efficient recursive evaluation of unknown sign combinations. Other approaches used the characteristic length of known secondary codes to identify their phases using relatively short subsequences, as investigated by Shivaramaiah et al. (2008), Liu et al. (2016), and Di Grazia et al. (2023). Despite these improvements, MH processing has generally been associated with relatively short coherent spans (i.e. short coherent integration length) because of the nominal exponential growth of the hypothesis space.

For longer coherent integrations, other approaches use the known secondary code directly, performing correlation over its possible phases. Leclère and Landry (2016) and Leclère et al. (2017b) investigated methods for reducing the computational complexity of full secondary-code correlation, including recursive reuse of correlation results and secondary-code decomposition. Efficient FPGA implementations of high-sensitivity secondary-code acquisition were also investigated in Leclère et al. (2017a).

Between short-span MH and full secondary-code correlation, several methods have explored intermediate coherent integration strategies. Leclère and Landry (2018, 2019) investigated combining secondary-code correlations to enable intermediate coherent integration with reduced complexity, while Qiu et al. (2021) proposed partitioning the coherent integration interval and evaluating shorter MH combinations before combining the selected results. These approaches illustrate the interest in intermediate coherent spans, for which the sensitivity benefits of longer integration must be balanced against the complexity of handling secondary-code uncertainty.

Among these approaches, this work focuses on MH processing. For a coherent integration length spanning $N_C$ primary-code periods, MH tests the possible sign sequences affecting the corresponding primary-code correlation results. Since a common reversal of all signs produces the same magnitude, the nominal search space contains $2^{N_\mathrm{C}-1}$ hypotheses (Borio et al., 2011). Direct evaluation therefore grows exponentially with $N_\mathrm{C}$. Corazza et al. (2007) reduced the arithmetic cost by reusing partial sums through a tree structure at the expense of additional storage, while Wang et al. (2014) showed for GPS L1 C/A that the hypotheses can be ordered according to a Gray-code scheme, so that only one sign changes between consecutive hypotheses and each new coherent sum can be obtained recursively from the previous one. However, for unknown navigation-data bits, every binary sign sequence remains possible. The Gray-code recursion therefore reduces the cost of evaluating each successive hypothesis, but does not remove the exponential growth in the number of hypotheses.

The situation is different when the sign transitions are produced by a deterministic secondary code. In that case, the received sign sequence is not arbitrary: for a selected coherent span $N_\mathrm{C}$, it must correspond to a subsequence of the known secondary code. Although previous work has exploited secondary-code structure in several ways, to our knowledge, no previous study has examined the recursive MH approach in depth over the complete range from short coherent spans to the full secondary-code period. In particular, when the nominal $2^{N_\mathrm{C}-1}$ hypothesis space becomes larger than the set of sign patterns that can actually be produced by the secondary code, it is not necessary to abandon MH and switch directly to conventional secondary-code correlation. Instead, the minimum-change recursion can be continued over only the physically realizable hypotheses. Exploiting this code-constrained MH space over the complete range of coherent integration lengths is the focus of this paper.

The central observation is that the number of physically realizable hypotheses initially follows the complete binary space, then becomes sparse (i.e. only a small subset of all hypotheses is possible), and ultimately saturates at no more than the number of secondary-code phases, $N_\mathrm{S}$. The proposed approach therefore extends the Gray-code minimum-change principle from the complete binary hypothesis space to this code-dependent sparse subset, ordering the realizable hypotheses so that consecutive coherent sums differ by as few sign changes as possible.

Accordingly, this paper investigates how recursive MH processing can be extended from the full exponentially large binary hypothesis space to the subset of sign hypotheses that are physically realizable for a deterministic secondary code. The signals considered in this work are the pilot channels of BeiDou B1C, Galileo E1 and E5, GPS L1C and L5, and Pulsar X1 and X5. Section 2 places the proposed processing within the overall acquisition chain, introduces secondary-code correlation (SCC) as the main complexity baseline, and summarizes the characteristics of the signals considered. Section 3 reviews conventional MH processing and its recursive evaluation, including the binary-tree and Gray-code approaches, and discusses related methods from the literature. Section 4 then uses the deterministic secondary-code structure to characterize the physically realizable hypotheses, their transition distances, and an efficient recursive ordering over the resulting sparse hypothesis set. Section 5 evaluates the resulting arithmetic complexity, covering the full secondary-code period for the shorter codes and coherent spans up to $N_\mathrm{C} = 100$ for L1C and B1C, and provides approximate complexity models and comparisons with direct and fast Fourier transform (FFT)-based SCC. Section 6 discusses the relationship with previous recursive secondary-code methods, the non-coherent extension, implementation considerations, and reproducibility of the results, before Section 7 summarizes the main conclusions.

## 2. ACQUISITION CONTEXT AND SECONDARY-CODE CORRELATION BASELINES

### 2.1. Acquisition context

The processing studied here takes place after correlation with the primary spreading code. In a parallel code-phase search (PCPS), one FFT-based circular correlation produces all code-delay values for a given Doppler bin at once. The same abstraction also applies to a bank of massively parallel correlators. Consequently, the primary-code result for period $i$ is naturally represented by a complex vector $\boldsymbol{r}_i$ containing the correlation values for all tested code delays. The proposed MH or SCC processing combines $N_\mathrm{C}$ consecutive vectors before magnitude computation and threshold testing, as illustrated in Figure 1. Details of the possible implementations for the extended coherent integration can be found in Leclère et al. (2026).

Because all methods compared below operate on the same correlation vectors, the arithmetic metric used throughout the paper is the number of complex vector additions or subtractions required after primary-code correlation. A vector operation acts on all code delays simultaneously. If each vector contains $N_\tau$ delay samples, all reported vector-operation counts can be multiplied by $N_\tau$ to obtain the corresponding number of scalar complex additions. This metric isolates the processing that changes between the compared sign-handling strategies.

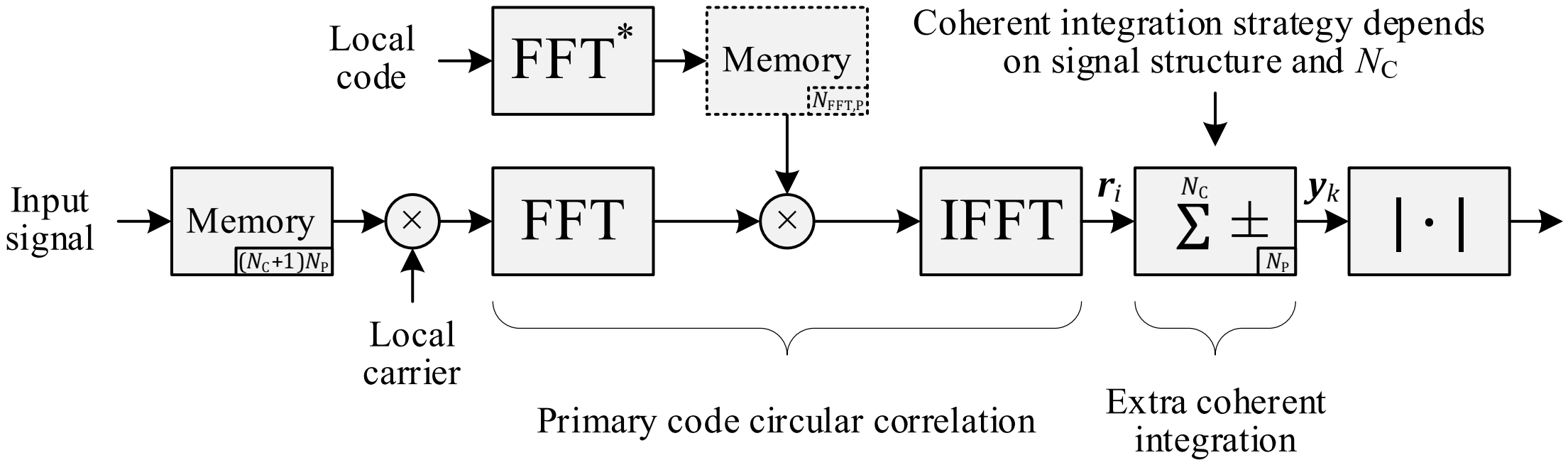

*Figure 1: Acquisition architecture for coherent integration beyond the primary code period*

### 2.2. Signals for which partial coherent integration is useful

A full secondary-code period is not always the most useful coherent integration span. A long primary-code period already provides substantial coherent integration time with a small $N_\mathrm{C}$; a very long secondary code makes full phase search expensive; high primary-code chip counts increase the cost and memory associated with every additional period; and higher received power can meet a target sensitivity with fewer coherent periods (Leclère et al., 2026).

These different motivations for a coherent integration time smaller than the secondary code period are illustrated by the signals considered in this work, whose relevant characteristics are summarized in Table 1 (China Satellite Navigation Office, 2017; European Union, 2025; U.S. Department of Defense, 2022a, 2022b; Xona Space Systems, 2026; Leclère et al., 2025). Note that E1 and L5 each use a unique secondary code, whereas the other signals use families of secondary codes. Moreover, Pulsar X1 and X5 use the same secondary code family.

### 2.3. Direct and FFT-based partial secondary-code correlation

For direct partial SCC, every possible starting phase of the known secondary code is tested using the $N_\mathrm{C}$ available primary-code correlation vectors. Let $s[m] \in \{+1, -1\}, m = 0, \ldots, N_\mathrm{S} - 1$, denote the secondary code, extended periodically. For a candidate secondary-code phase $m$, the coherent correlation vector is computed as

$$\boldsymbol{y}_m = \sum_{i=0}^{N_\mathrm{C}-1} s[(m + i) \bmod N_\mathrm{S}]\, \boldsymbol{r}_i, \tag{1}$$

with $m = 0, \ldots, N_\mathrm{S} - 1$. Each secondary-code phase requires $N_\mathrm{C} - 1$ complex vector additions/subtractions. With $C$ denoting the number of complex vector additions/subtractions performed on the primary-code correlation vectors, the cost of the direct partial SCC is

$$C_\mathrm{SCC,D} = N_\mathrm{S}\,(N_\mathrm{C} - 1). \tag{2}$$

When $N_\mathrm{C} = N_\mathrm{S}$, the partial SCC becomes the full SCC, and the cost is $N_\mathrm{S}(N_\mathrm{S} - 1)$. The cost grows linearly with $N_\mathrm{C}$, but its slope is set by the full secondary-code length even when $N_\mathrm{C}$ is small. However, this operation count assumes that all $N_\mathrm{S}$ secondary-code phases are evaluated independently. For short coherent spans, several phases can produce identical or sign-inverted secondary-code subsequences, yielding the same correlation magnitude. Evaluating all these phases independently is therefore unnecessarily redundant. Direct partial SCC is consequently used here as a general complexity reference rather than as an optimized implementation for all $N_\mathrm{C}$.

*Table 1. Representative tiered-signal parameters relevant to partial coherent integration*

| Signal | Primary code | Secondary code | Why partial $N_\mathrm{C}$ is attractive |
| --- | --- | --- | --- |
| Galileo E1 pilot | 4 ms<br>4092 chips | 100 ms<br>25 chips<br>1 code | Relatively long coherent integration time with a few primary periods. |
| Pulsar X1 pilot | 1 ms<br>1023 chips | 100 ms<br>100 chips<br>20 codes | Good sensitivity with few $N_\mathrm{C}$ thanks to higher power. |
| GPS L1C pilot | 10 ms<br>10230 chips | 18 s<br>1800 chips<br>210 codes | Long coherent integration with a few primary periods. Very long secondary code. |
| BeiDou B1C pilot | 10 ms<br>10230 chips | 18 s<br>1800 chips<br>63 codes | Long coherent integration with a few primary periods. Very long secondary code. |
| GPS L5 pilot | 1 ms<br>10230 chips | 20 ms<br>20 chips<br>1 code | High primary-code processing cost. |
| Galileo E5a/E5b pilot | 1 ms<br>10230 chips | 100 ms<br>100 chips<br>100 codes | High primary-code processing cost. |
| Pulsar X5 pilot | 1 ms<br>10230 chips | 100 ms<br>100 chips<br>20 codes | High primary-code processing cost. Good sensitivity with few $N_\mathrm{C}$ thanks to higher power. |

FFT-based SCC provides another implementation option. For the radix-2 model adopted here, a circular SCC is implemented using a padded FFT length $N_\mathrm{FFT} = 2^{\lceil \log_2(2N_\mathrm{S}) \rceil}$. The factor 2 provides the required extension before zero padding, while the power-of-two length follows the radix-2 complexity model. Other FFT algorithms can support different lengths and have different computational complexities, so the resulting model is specific to the assumptions considered rather than universally applicable.

To compare FFT-based SCC with the complex vector additions/subtractions used for MH and direct partial SCC, the arithmetic complexity is expressed in complex-addition equivalents. A complex addition requires two real additions, while a generic complex multiplication requires four real multiplications and two real additions. Following the equal-weight convention used in Leclère et al. (2026), one real addition and one real multiplication are each assigned the same elementary operation cost. Under this assumption, a complex multiplication is equivalent to three complex additions.

For a radix-2 FFT of length $N_\mathrm{FFT}$, the conventional operation count is $N_\mathrm{FFT} \log_2(N_\mathrm{FFT})$ complex additions and $\frac{N_\mathrm{FFT}}{2} \log_2(N_\mathrm{FFT})$ complex multiplications (Lyons, 2011). Expressing both contributions in complex-addition equivalents, the cost of one FFT is therefore

$$\begin{aligned} C_\mathrm{FFT} &= N_\mathrm{FFT} \log_2(N_\mathrm{FFT}) + \frac{3}{2} N_\mathrm{FFT} \log_2(N_\mathrm{FFT}) \\ &= \frac{5}{2} N_\mathrm{FFT} \log_2(N_\mathrm{FFT}). \end{aligned} \tag{3}$$

Assuming that the FFT of the local secondary code is precomputed, one FFT-based correlation requires one forward FFT of the received correlation sequence, one pointwise complex product, and one inverse FFT. The two transforms therefore require $5N_\mathrm{FFT} \log_2(N_\mathrm{FFT})$ complex-addition equivalents, while the $N_{\mathrm{FFT}}$ pointwise complex multiplications contribute another $3N_{\mathrm{FFT}}$ equivalents. The total cost of FFT-based SCC is consequently

$$C_{\mathrm{SCC,FFT}} = 5N_{\mathrm{FFT}} \log_2(N_{\mathrm{FFT}}) + 3N_{\mathrm{FFT}}. \tag{4}$$

*Table 2. Arithmetic complexity of direct and FFT full SCC*

| $N_{\mathrm{S}}$ | $N_{\mathrm{FFT}}$ | $C_{\mathrm{SCC,D}}$ | $C_{\mathrm{SCC,FFT}}$ |
| --- | --- | --- | --- |
| 20 | 64 | 380 | 2112 |
| 25 | 64 | 600 | 2112 |
| 100 | 256 | 9900 | 11 008 |
| 1800 | 4096 | 3 238 200 | 258 048 |

Table 2 compares the arithmetic complexity of direct full SCC (Eq. (2) with $N_{\mathrm{C}} = N_{\mathrm{S}}$) and FFT-based SCC (Eq. (4)) for the secondary-code lengths considered in this work. Under the adopted radix-2 FFT model, direct SCC remains less computationally expensive for all coherent spans up to the full secondary-code period when $N_{\mathrm{S}} \leq 100$. This is consistent with the general observation that the overhead associated with FFT-based correlation can outweigh its computational advantages for short sequences. For $N_{\mathrm{S}} = 1800$, however, FFT-based SCC becomes more efficient than direct partial SCC for $N_{\mathrm{C}} \geq 145$. A mixed-radix, arbitrary-length, or platform-specific FFT can change this conclusion; the exact implementation should therefore be benchmarked on the target receiver.

## 3. FULL-SPACE MULTI-HYPOTHESIS COHERENT INTEGRATION

### 3.1. Nominal hypothesis space

Using the notation introduced in Section 2, $\boldsymbol{r}_i$ is the complex primary-code correlation vector obtained during the $i$-th primary-code period. For a candidate sign hypothesis $\boldsymbol{h} = [h_0, h_1, \ldots, h_{N_{\mathrm{C}}-1}]$ with $h_i$ in $\{+1, -1\}$, the coherently combined vector is

$$\boldsymbol{y}(\boldsymbol{h}) = \sum_{i=0}^{N_{\mathrm{C}}-1} h_i \boldsymbol{r}_i. \tag{5}$$

Acquisition then evaluates the magnitude, or squared magnitude, of every element of $\boldsymbol{y}$. Multiplying all $h_i$ by $-1$ changes only the common sign of $\boldsymbol{y}$ and therefore leaves the acquisition statistic unchanged. One sign can consequently be fixed without loss of generality, leaving

$$N_{\mathrm{H}} = 2^{N_{\mathrm{C}}-1} \tag{6}$$

nominal MH hypotheses.

For illustration, consider $N_{\mathrm{C}} = 4$. Fixing the first sign $h_0$ to $+1$ leaves $2^{4-1} = 8$ nominal hypotheses, and the corresponding coherent sums can be written compactly as

$$\begin{bmatrix} \boldsymbol{y}_0 \\ \boldsymbol{y}_1 \\ \boldsymbol{y}_2 \\ \boldsymbol{y}_3 \\ \boldsymbol{y}_4 \\ \boldsymbol{y}_5 \\ \boldsymbol{y}_6 \\ \boldsymbol{y}_7 \end{bmatrix} = \begin{bmatrix} 1 & 1 & 1 & 1 \\ 1 & 1 & 1 & -1 \\ 1 & 1 & -1 & 1 \\ 1 & 1 & -1 & -1 \\ 1 & -1 & 1 & 1 \\ 1 & -1 & 1 & -1 \\ 1 & -1 & -1 & 1 \\ 1 & -1 & -1 & -1 \end{bmatrix} \begin{bmatrix} \boldsymbol{r}_0 \\ \boldsymbol{r}_1 \\ \boldsymbol{r}_2 \\ \boldsymbol{r}_3 \end{bmatrix}. \tag{7}$$

Each row of the matrix corresponds to one candidate sign sequence. The first column of the matrix is fixed to $+1$, while the remaining $N_{\mathrm{C}} - 1$ signs span all binary combinations.

The exponential growth of the number of hypotheses is unavoidable when the signs over the selected span are genuinely unconstrained. GPS L1 C/A data-bit transitions are a representative case: before bit synchronization, the future data sequence is unknown, so all local bit combinations may occur. Deterministic secondary codes are different because the signs are drawn from a known periodic sequence; Section 4 builds on this distinction.

### 3.2. Full-space evaluation methods

The nominal MH formulation of Eq. (5) requires the coherent sum $\boldsymbol{y}(\boldsymbol{h})$ to be evaluated for each of the $2^{N_{\mathrm{C}}-1}$ sign hypotheses. The different full-space implementations considered below produce exactly the same set of coherent sums; they differ only in how intermediate results are reused from one hypothesis to another.

The most direct implementation evaluates each hypothesis independently using Eq. (5). For every candidate sign vector $\boldsymbol{h}$, the $N_{\mathrm{C}}$ primary-code correlation vectors are combined from scratch, requiring $N_{\mathrm{C}} - 1$ complex vector additions or subtractions. Repeating this operation for all hypotheses gives

$$\begin{aligned} C_{\mathrm{raw}} &= (N_{\mathrm{C}} - 1)\, N_{\mathrm{H}} \\ &= (N_{\mathrm{C}} - 1)\, 2^{N_{\mathrm{C}}-1} \end{aligned} \tag{8}$$

vector complex additions/subtractions.

Corazza et al. (2007) reduce this arithmetic complexity by reusing partial sums in a binary tree. Each level extends all partial hypotheses by one new sign, so the total number of vector additions/subtractions is

$$C_{\mathrm{tree}} = 2^{N_{\mathrm{C}}} - 2\,. \tag{9}$$

The tree avoids recomputing complete coherent sums, but the saving is obtained by retaining an increasing set of partial sums and by managing the tree traversal. The exact storage depends on whether the implementation is optimized for time or memory, but it grows with the number of active partial hypotheses.

A different reuse strategy orders the complete hypothesis set as a Gray-code (Wang et al., 2014). Consecutive hypotheses differ in exactly one sign, so after the first coherent sum has been computed, each subsequent result is obtained by a single update of the complete previous result. If sign $k$ changes,

$$\boldsymbol{y}_{\mathrm{new}} = \boldsymbol{y}_{\mathrm{old}} \pm 2\boldsymbol{r}_k. \tag{10}$$

Using our illustration example of $N_{\mathrm{C}} = 4$, Eq.(7) is rewritten as

$$\begin{bmatrix} \boldsymbol{y}_0 \\ \boldsymbol{y}_1 \\ \boldsymbol{y}_3 \\ \boldsymbol{y}_2 \\ \boldsymbol{y}_6 \\ \boldsymbol{y}_7 \\ \boldsymbol{y}_5 \\ \boldsymbol{y}_4 \end{bmatrix} = \begin{bmatrix} 1 & 1 & 1 & 1 \\ 1 & 1 & 1 & -1 \\ 1 & 1 & -1 & -1 \\ 1 & 1 & -1 & 1 \\ 1 & -1 & -1 & 1 \\ 1 & -1 & -1 & -1 \\ 1 & -1 & 1 & -1 \\ 1 & -1 & 1 & 1 \end{bmatrix} \begin{bmatrix} \boldsymbol{r}_0 \\ \boldsymbol{r}_1 \\ \boldsymbol{r}_2 \\ \boldsymbol{r}_3 \end{bmatrix}, \tag{11}$$

and is actually computed as

$$\begin{bmatrix} \boldsymbol{y}_0 \\ \boldsymbol{y}_1 \\ \boldsymbol{y}_3 \\ \boldsymbol{y}_2 \\ \boldsymbol{y}_6 \\ \boldsymbol{y}_7 \\ \boldsymbol{y}_5 \\ \boldsymbol{y}_4 \end{bmatrix} = \begin{bmatrix} \boldsymbol{r}_0 + \boldsymbol{r}_1 + \boldsymbol{r}_2 + \boldsymbol{r}_3 \\ \boldsymbol{y}_0 - 2\boldsymbol{r}_3 \\ \boldsymbol{y}_1 - 2\boldsymbol{r}_2 \\ \boldsymbol{y}_3 + 2\boldsymbol{r}_3 \\ \boldsymbol{y}_2 - 2\boldsymbol{r}_1 \\ \boldsymbol{y}_6 - 2\boldsymbol{r}_3 \\ \boldsymbol{y}_7 + 2\boldsymbol{r}_2 \\ \boldsymbol{y}_5 + 2\boldsymbol{r}_3 \end{bmatrix}. \tag{12}$$

The first row costs $N_\mathrm{C} - 1$ operations, and each of the remaining $2^{N_\mathrm{C}-1} - 1$ rows costs one operation. Therefore, the cost to evaluate the full-space using Gray-code scheme is

$$C_{\mathrm{Gray}} = N_\mathrm{C} + 2^{N_\mathrm{C}-1} - 2. \tag{13}$$

Table 3 summarizes the three methods, and emphasizes why Gray code recursion is an attractive full-space baseline: it combines the lowest arithmetic count among these approaches with a single running coherent result. Compared with the binary tree, Gray code recursion approximately halves the dominant exponential term because it requires only one update per additional hypothesis, whereas with the binary tree method each partial result branches into two, $+\boldsymbol{r}_i$ and $-\boldsymbol{r}_i$ (Corazza et al., 2007).

A Gray-code ordering of the complete hypothesis space was previously proposed by Wang et al. (2014) for weak GPS L1 C/A acquisition. In that literature, the sign ambiguity caused by the data sequence led to an exponentially large hypothesis search space size (thus, Gray code recursion primarily improved how the complete set was evaluated in this case). However, the Gray-code recursion method applied here extends this work by leveraging the deterministic sequence of secondary codes to reduce the size of the hypothesis search space. With a deterministic secondary code, the same minimum change principle (i.e., minimization of the cumulative Hamming distance across the traversal of all hypotheses in the set) can be extended here despite the complete set of hypotheses no longer being required. This extension will be discussed in Section 4.

### 3.3. Related structured MH approaches

Several approaches have been proposed to reduce the computational complexity of coherent integration under unknown sign transitions through the structure of the hypothesis space or evaluating multiple hypotheses simultaneously.

Borio (2011) proposed a method for evaluating the complete hypothesis space using m-sequences and a modified Walsh-Hadamard (WH) transform. The m-sequence contains every possible sign combination as an overlapping subsequence, allowing all coherent correlation results to be evaluated through circular correlation. The modified WH transform implements this computation through successive addition/subtraction stages. Although the transform provides an efficiently structured implementation, its arithmetic operation count, under the vector-addition metric adopted here, remains equivalent to independently evaluating all hypotheses. Borio also investigated the constraints imposed by known secondary codes. For pilot signals, these constraints are accounted for through circular correlation with the actual secondary code, corresponding to the FFT-based partial SCC approach considered in this work. This avoids the nominal exponential hypothesis search but does not explicitly eliminate repeated hypotheses or apply minimum-change recursive evaluation.

*Table 3. Comparison of multi-hypothesis full-space evaluation methods*

| Method | Reuse principle | Vector operations | Intermediate storage |
| --- | --- | --- | --- |
| Raw | Recompute each hypothesis | $(N_\mathrm{C} - 1)2^{N_\mathrm{C}-1}$ | One running result |
| Binary tree | Reuse partial sums | $2^{N_\mathrm{C}} - 2$ | Growing set of partial sums |
| Gray code recursion | Reuse complete previous result | $N_\mathrm{C} + 2^{N_\mathrm{C}-1} - 2$ | One running result |

Qiu et al. (2021) proposed a partial correlation method (PCM) for BeiDou B1C acquisition, dividing an $N$-period coherent integration into two shorter intervals. Each interval is processed independently using a constructed sequence containing its possible sign hypotheses, and only the maximum-magnitude coherent correlation result from each interval is retained. The two selected results are subsequently combined coherently using both possible relative signs. This substantially reduces the hypothesis search compared with conventional full-length MH processing. However, the method does not reproduce exhaustive coherent MH maximization, since combinations involving non-maximal partial results are discarded. Although the proposed implementation uses a constructed sequence and matched-filter architecture, it does not exploit optimized recursive evaluation of successive hypotheses. The recursive method proposed in this work could therefore be used to evaluate the hypotheses within each portion of PCM, potentially reducing its computational complexity further.

Van der Merwe et al. (2021) proposed an FFT-based acquisition technique using a modified LFSR sequence whose overlapping subsequences contain the possible sign hypotheses. Multiple independent correlations are thereby replaced by a single larger FFT-based correlation. This approach provides computational advantages over conventional FFT-based MH acquisition, but the constructed sequence covers the nominal hypothesis space rather than the distinct sign patterns of a specific transmitted secondary code. Its length consequently grows exponentially with the coherent integration span, limiting its applicability to long coherent integrations.

The present work combines three properties: restricting the search to the distinct physically realizable hypotheses, recursively evaluating the corresponding coherent correlations, and ordering the hypotheses to reduce the sign-invariant transition cost. This avoids evaluating impossible or repeated hypotheses while retaining the computational savings of recursive updates. Furthermore, since the proposed method operates directly on primary-code correlation results, it can be incorporated into other acquisition strategies requiring the evaluation of multiple coherent hypotheses, including partial-correlation approaches such as PCM of Qiu et al. (2021).

# 4. DETERMINISTIC SECONDARY CODE-CONSTRAINED MULTI-HYPOTHESES

## 4.1. Physically realizable hypotheses

For a secondary-code phase $m$, let us define the length-$N_{\mathrm{C}}$ sign hypothesis after global-sign normalization as

$$\boldsymbol{h}_m(N_{\mathrm{C}}) = s[m]\big[s[m], s[m+1], \ldots, s[m+N_{\mathrm{C}}-1]\big]. \tag{14}$$

The multiplication by the first chip makes the first element +1, so a sequence and its complete negative map to the same magnitude-equivalent hypothesis. Different secondary-code phases $m$ can produce the same normalized hypothesis $\boldsymbol{h}_m(N_{\mathrm{C}})$, particularly for short coherent spans.

Let $N_{\mathrm{RH}}(N_{\mathrm{C}})$ denote the number of distinct normalized vectors $\boldsymbol{h}_m(N_{\mathrm{C}})$ obtained while $m$ spans the $N_{\mathrm{S}}$ possible secondary-code phases. These are called physically realizable hypotheses throughout the remainder of the paper. By construction,

$$N_{\mathrm{RH}}(N_{\mathrm{C}}) \leq \min(2^{N_{\mathrm{C}}-1}, N_{\mathrm{S}}). \tag{15}$$

Let us consider the GPS L5Q secondary code to provide a concrete example. Table 4 lists every hypothesis for $N_{\mathrm{C}} = 4$, ordered according to a Gray code scheme, together with their number of occurrences in the cyclic secondary code and their corresponding starting phases. The associated chips are highlighted in the secondary-code sequence. In this case, all eight normalized hypotheses are physically realizable, so the complete Gray-code ordering can be followed directly.

Increasing the span by only one period already changes the structure. At $N_{\mathrm{C}} = 5$, the nominal space contains 16 hypotheses but only 15 are physically realizable, as shown in Table 5. The sequence 01000, as well as its inverted version 10111, does not occur in the L5Q secondary code. However, the loss of a single hypothesis does not yet prevent a unit-distance traversal: because the Gray-code ordering is cyclic, the sequence can simply be started after the missing hypothesis and terminated before it. More generally, a given set of physically realizable hypotheses may admit multiple orderings in which consecutive hypotheses differ by only one sign. This provides additional flexibility when selecting an optimal traversal.

The situation changes more significantly for $N_{\mathrm{C}} = 6$, shown in Table 6. Only 19 of the 32 nominal hypotheses are physically realizable, producing several gaps in the Gray space. A complete unit-distance traversal is then no longer possible; for example, hypothesis 010011 has no physically realizable neighbor at sign-invariant distance one. Transitions involving more than one sign change therefore become necessary, motivating the minimum-distance traversal developed in Section 4.3.

Figure 4 to Figure 9 extend this counting procedure over the analyzed codes. The black reference is the nominal MH space $2^{N_{\mathrm{C}}-1}$. Pulsar, Galileo E5, GPS L1C and BeiDou B1C contain multiple secondary codes, so the family mean and min-max envelope are shown.

These figures reveal three processing regimes. In the first, $N_{\mathrm{RH}} = 2^{N_{\mathrm{C}}-1}$: every normalized binary sign pattern occurs, the physically realizable set is the complete nominal space, and standard Gray ordering can be applied directly. In the second, $N_{\mathrm{RH}} < 2^{N_{\mathrm{C}}-1}$ and $N_{\mathrm{RH}} < N_{\mathrm{S}}$: some nominal sign patterns are impossible, so only the physically realizable hypotheses should be tested. This is the sparse intermediate regime addressed by the proposed traversal. In the third, $N_{\mathrm{RH}} = N_{\mathrm{S}}$: every secondary-code phase produces a distinct normalized hypothesis. The search size has saturated; increasing $N_{\mathrm{C}}$ no longer creates new hypotheses, although the transitions between the fixed hypotheses may become more expensive because longer windows are being compared.

*Table 4. Physically realizable GPS L5Q hypotheses for $N_{\mathrm{C}} = 4$. D/I indicates a direct/inverted occurrence*

| Hypothesis | Occurrences | Starting phases | L5 secondary code |
| --- | --- | --- | --- |
| 0000 | 3 | 0 (D)<br>1 (D)<br>19 (D) | **0000**0100110101001110<br>0**0000**100110101001110<br>**000**0010011010100111**0** |
| 0001 | 2 | 2 (D)<br>16 (I) | 00**0001**00110101001110<br>0000010011010100**1110** |
| 0011 | 3 | 6 (D)<br>14 (D)<br>17 (I) | 000001**0011**0101001110<br>00000100110101**0011**10<br>**0**0000100110101001**110** |
| 0010 | 2 | 3 (D)<br>8 (I) | 000**0010**0110101001110<br>00000100**1101**01001110 |
| 0110 | 3 | 5 (I)<br>7 (D)<br>13 (I) | 00000**1001**10101001110<br>0000010**0110**101001110<br>0000010011010**1001**110 |
| 0111 | 2 | 15 (D)<br>18 (I) | 000001001101010**0111**0<br>**00**0001001101010011**10** |
| 0101 | 3 | 9 (I)<br>10 (D)<br>11 (I) | 000001001**1010**1001110<br>0000010011**0101**001110<br>00000100110**1010**01110 |
| 0100 | 2 | 4 (D)<br>12 (D) | 0000**0100**110101001110<br>000001001101**0100**1110 |

*Table 5. Physically realizable GPS L5Q hypotheses for $N_{\mathrm{C}} = 5$. D/I indicates a direct/inverted occurrence*

| Hypothesis | Occurrences | Starting phases | L5 secondary code |
| --- | --- | --- | --- |
| 00000 | 2 | 0 (D)<br>19 (D) | **00000**100110101001110<br>**0000**010011010100111**0** |
| 00001 | 1 | 1 (D) | 0**00001**00110101001110 |
| 00011 | 1 | 16 (I) | **0**000010011010100**1110** |
| 00010 | 1 | 2 (D) | 00**00010**0110101001110 |
| 00110 | 1 | 6 (D) | 000001**00110**101001110 |
| 00111 | 2 | 14 (D)<br>17 (I) | 00000100110101**00111**0<br>**00**000100110101001**110** |
| 00101 | 1 | 8 (I) | 00000100**11010**1001110 |
| 00100 | 1 | 3 (D) | 000**00100**110101001110 |
| 01100 | 2 | 5 (I)<br>13 (I) | 00000**10011**0101001110<br>0000010011010**10011**10 |
| 01101 | 1 | 7 (D) | 0000010**01101**01001110 |
| 01111 | 1 | 18 (I) | **000**001001101010011**10** |
| 01110 | 1 | 15 (D) | 000001001101010**01110** |
| 01010 | 2 | 9 (I)<br>10 (D) | 000001001**10101**001110<br>0000010011**01010**01110 |
| 01011 | 1 | 11 (I) | 00000100110**10100**1110 |
| 01001 | 2 | 4 (D)<br>12 (D) | 0000**01001**10101001110<br>000001001101**01001**110 |
| 01000 | 0 | — | not present |

Among the analyzed signal families, GPS L1C exhibits a particularly wide min-max envelope (Figure 8). This is largely associated with its two overlay-code constructions: PRNs 1–63 use the S1 sequence alone, whereas PRNs 64–210 combine S1 and S2 through an XOR operation. The first group approaches saturation considerably earlier than the second. For example, at $N_{\mathrm{C}} = 12$, the mean number of realizable hypotheses is approximately 1791 for the first group, compared with 1198 for the second. The wide envelope therefore mainly reflects differences between these two code constructions.

*Table 6. Physically realizable GPS L5Q hypotheses for $N_{\mathrm{C}} = 6$. D/I indicates a direct/inverted occurrence*

| Hypothesis | Occurrences | Starting phases | L5 secondary code |
|---|---|---|---|
| 000000 | 1 | 19 (D) | **00000**10011010100111**0** |
| 000001 | 1 | 0 (D) | **000001**00110101001110 |
| 000011 | 0 | — | not present |
| 000010 | 1 | 1 (D) | 0**000010**0110101001110 |
| 000110 | 0 | — | not present |
| 000111 | 1 | 16 (I) | **00**00010011010100**1110** |
| 000101 | 0 | — | not present |
| 000100 | 1 | 2 (D) | 00**000100**110101001110 |
| 001100 | 0 | — | not present |
| 001101 | 1 | 6 (D) | 000001**001101**01001110 |
| 001111 | 1 | 17 (I) | **000**00100110101001**110** |
| 001110 | 1 | 14 (D) | 00000100110101**001110** |
| 001010 | 1 | 8 (I) | 00000100**110101**001110 |
| 001011 | 0 | — | not present |
| 001001 | 1 | 3 (D) | 000**001001**10101001110 |
| 001000 | 0 | — | not present |
| 011000 | 1 | 13 (I) | 0000010011010**100111**0 |
| 011001 | 1 | 5 (I) | 00000**100110**101001110 |
| 011011 | 0 | — | not present |
| 011010 | 1 | 7 (D) | 0000010**011010**1001110 |
| 011110 | 0 | — | not present |
| 011111 | 1 | 18 (I) | **0000**01001101010011**10** |
| 011101 | 0 | — | not present |
| 011100 | 1 | 15 (D) | **0**00001001101010**01110** |
| 010100 | 1 | 10 (D) | 0000010011**010100**1110 |
| 010101 | 1 | 9 (I) | 000001001**101010**01110 |
| 010111 | 0 | — | not present |
| 010110 | 1 | 11 (I) | 00000100110**101001**110 |
| 010010 | 0 | — | not present |
| 010011 | 2 | 4 (D)<br>12 (D) | 0000**010011**0101001110;<br>000001001101**010011**10 |

These figures therefore characterize the evolution of the physically realizable hypothesis count with $N_{\mathrm{C}}$ for each analyzed signal. In particular, they identify the coherent span at which the realizable set first departs from the nominal exponential growth and quantify its subsequent progression toward saturation. This code-dependent characterization provides the basis for evaluating the complexity of recursive MH processing across the different coherent integration spans.

## 4.2. Characteristic length and phase distinguishability

The third regime is closely related to the characteristic-length concept previously used for secondary-code synchronization. Shivaramaiah et al. (2008) used short secondary-code subsequences to identify Galileo secondary-code phase and reported characteristic lengths for the Galileo code families; Di Grazia et al. (2023) later used the characteristic-length concept for long secondary-code acquisition.

The conventional characteristic length $L$ is the shortest window length for which every cyclic secondary-code phase produces a different signed subsequence. Consequently, observing any length-$L$ subsequence uniquely determines the secondary-code phase. For acquisition based on magnitude, however, two subsequences that are exact negatives are indistinguishable. We therefore define a sign-invariant characteristic length $L_{\pm}$ as the smallest $N_{\mathrm{C}}$ for which all $N_{\mathrm{S}}$ phases remain distinct after the

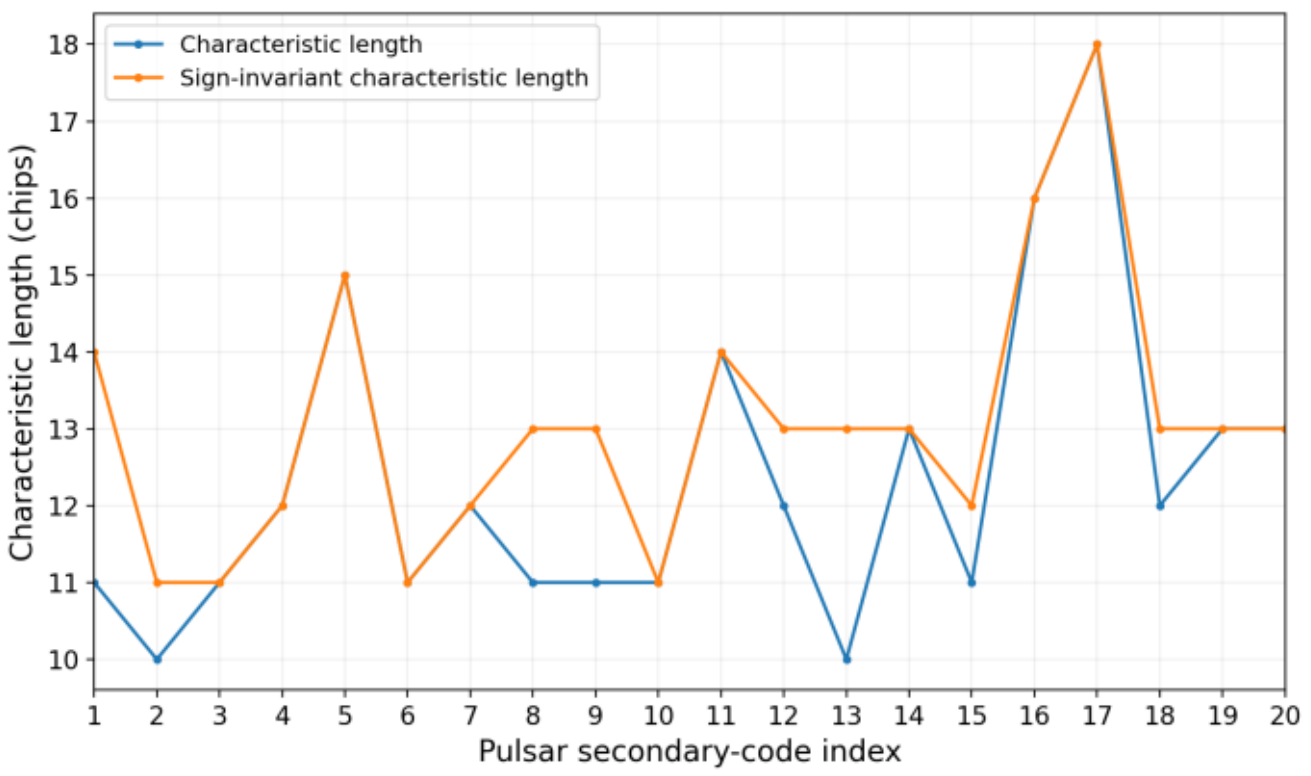

*Figure 2: Conventional and sign-invariant characteristic lengths for each of the 20 Pulsar X1/X5 secondary codes*

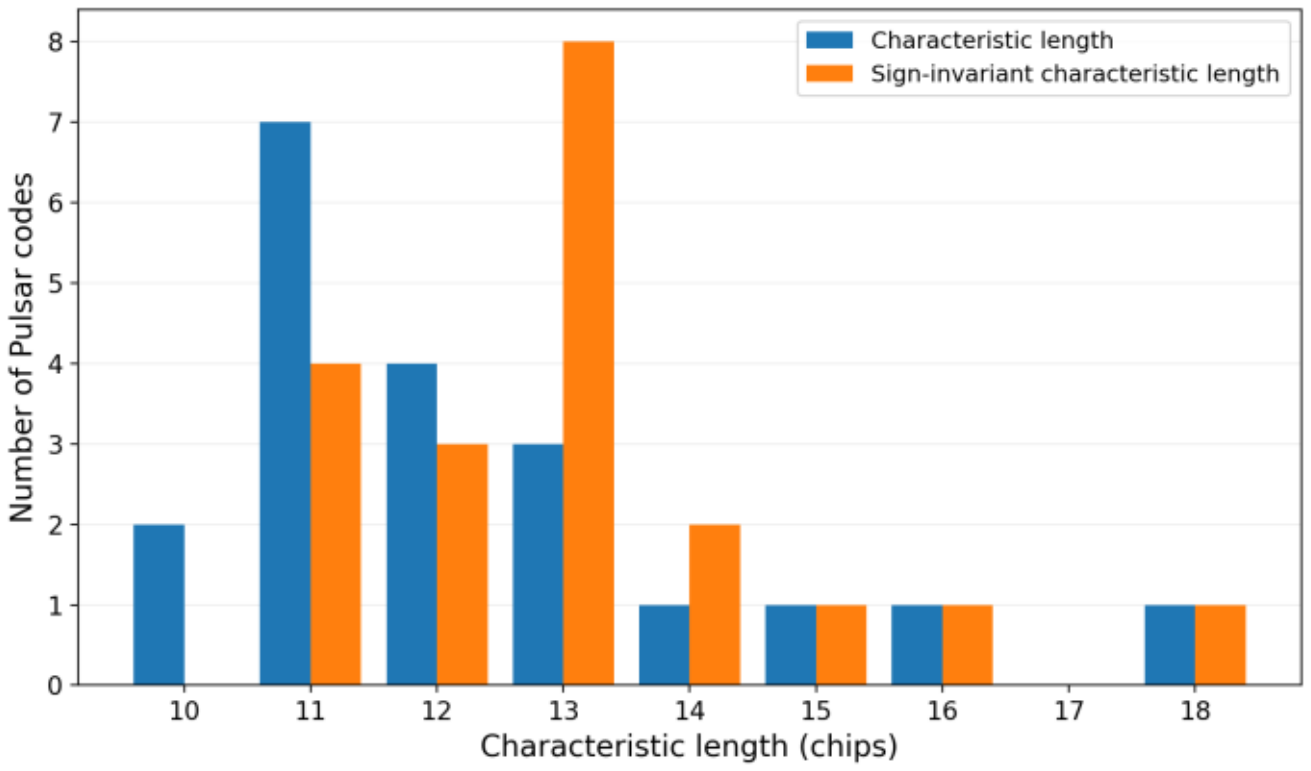

*Figure 3: Distribution of conventional and sign-invariant characteristic lengths of the 20 Pulsar X1/X5 secondary codes*

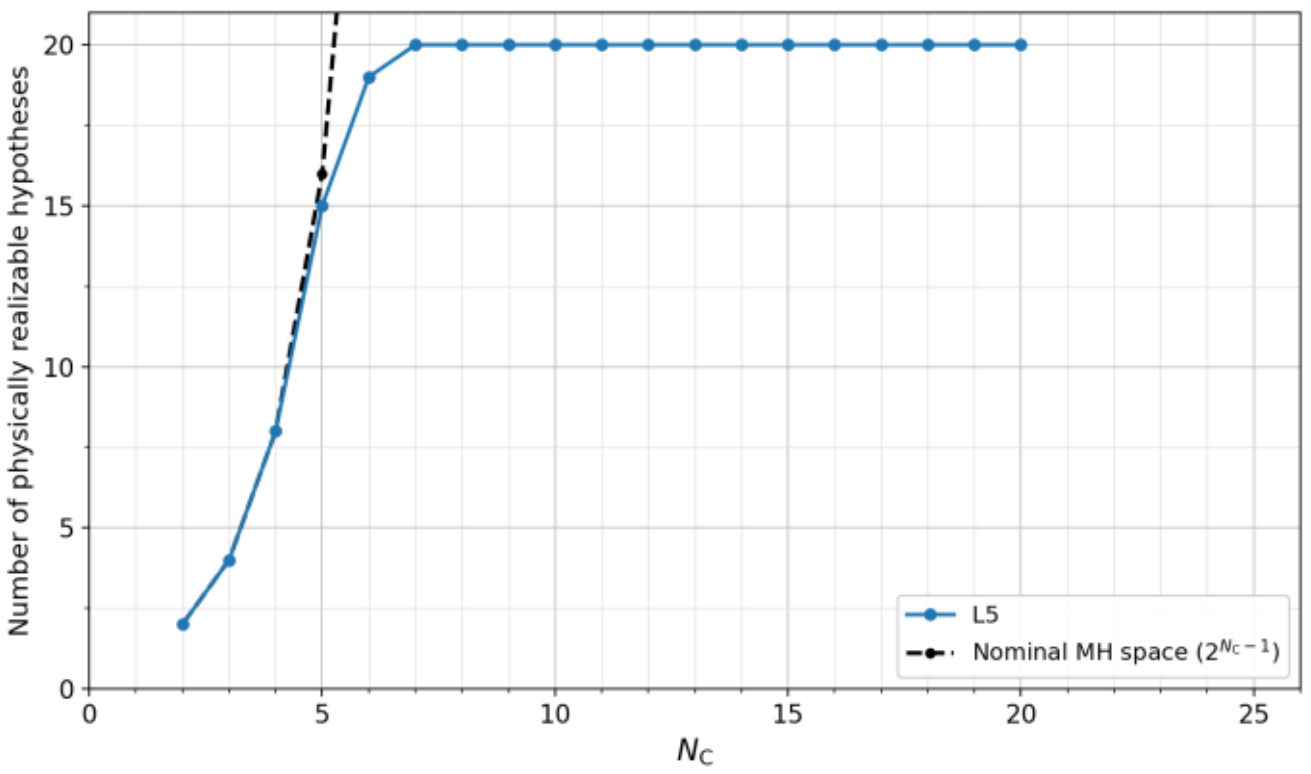

*Figure 4: Number of physically realizable hypotheses for GPS L5Q secondary code*

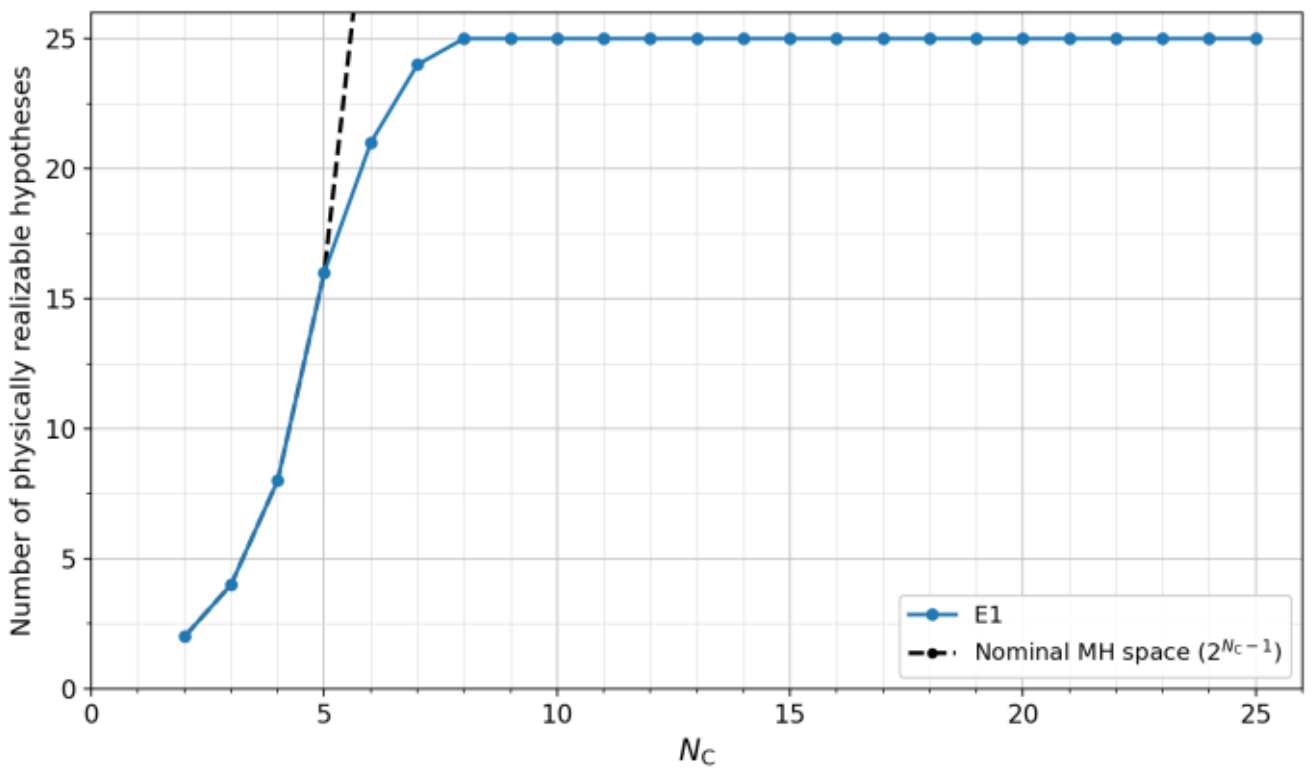

*Figure 5: Number of physically realizable hypotheses for Galileo E1C secondary code*

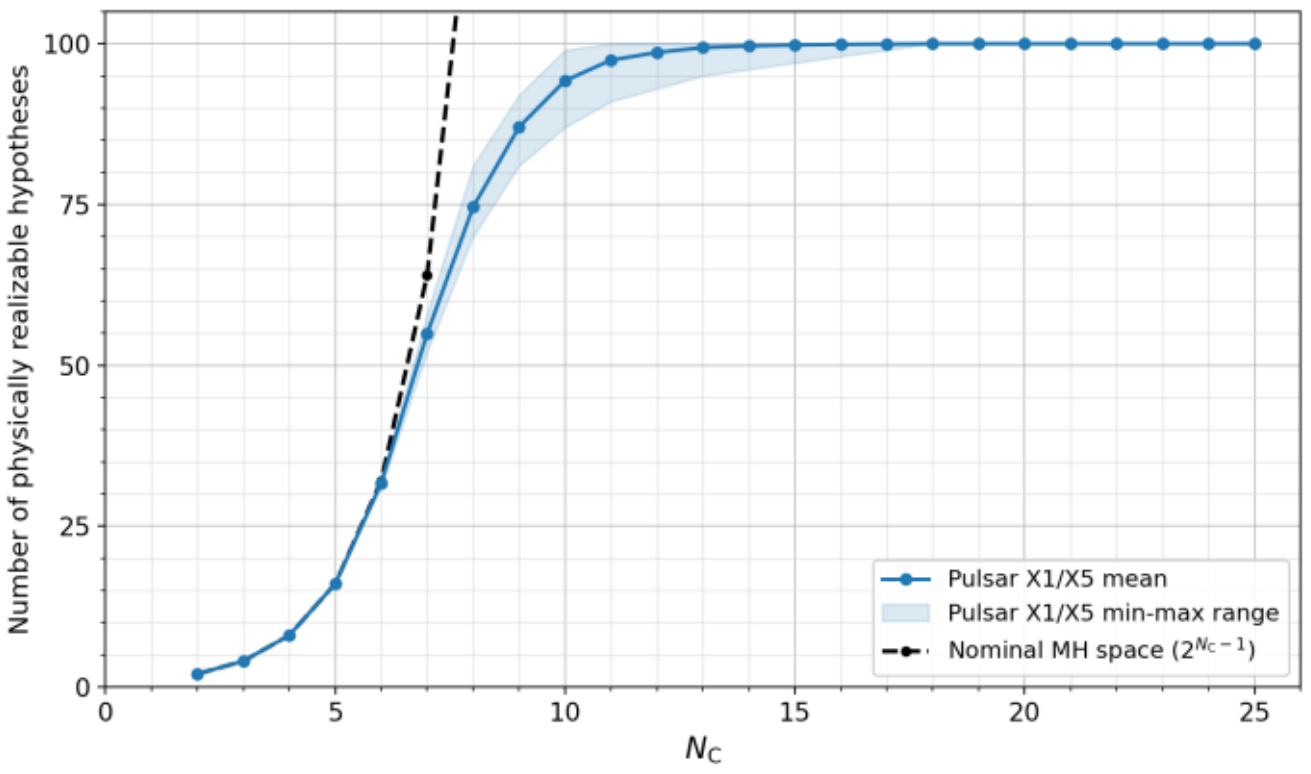

*Figure 6: Number of physically realizable hypotheses for Pulsar X1/X5 secondary code family (mean and min-max range)*

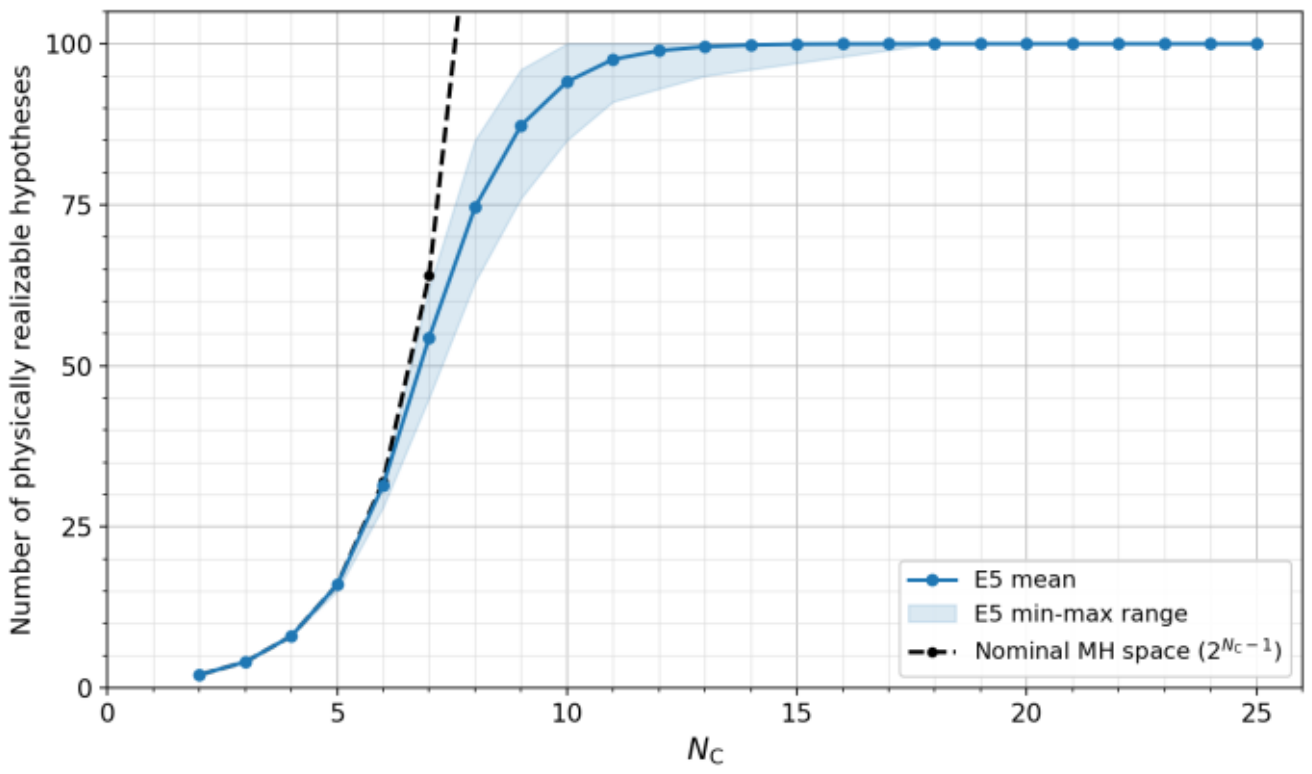

*Figure 7: Number of physically realizable hypotheses for Galileo E5 pilot secondary code family (mean and min-max range)*

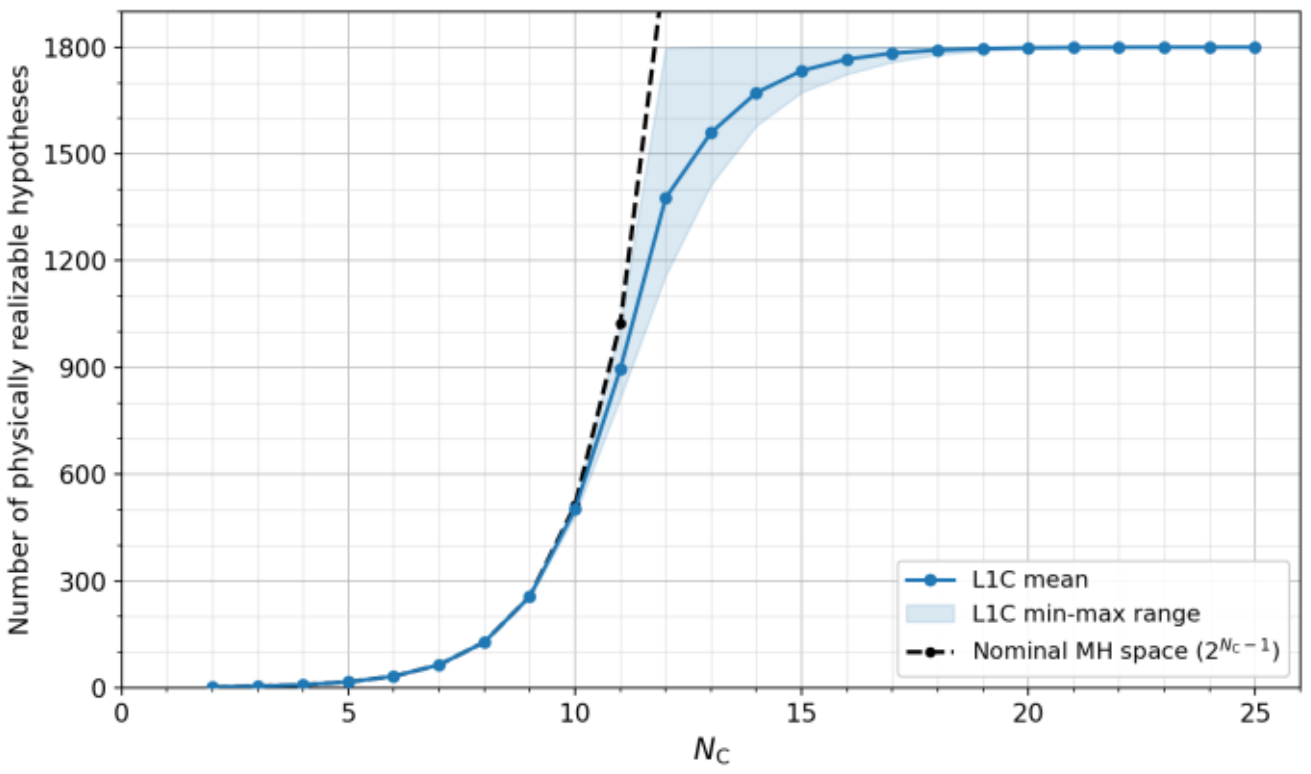

*Figure 8: Number of physically realizable hypotheses for GPS L1C secondary code family (mean and min-max range)*

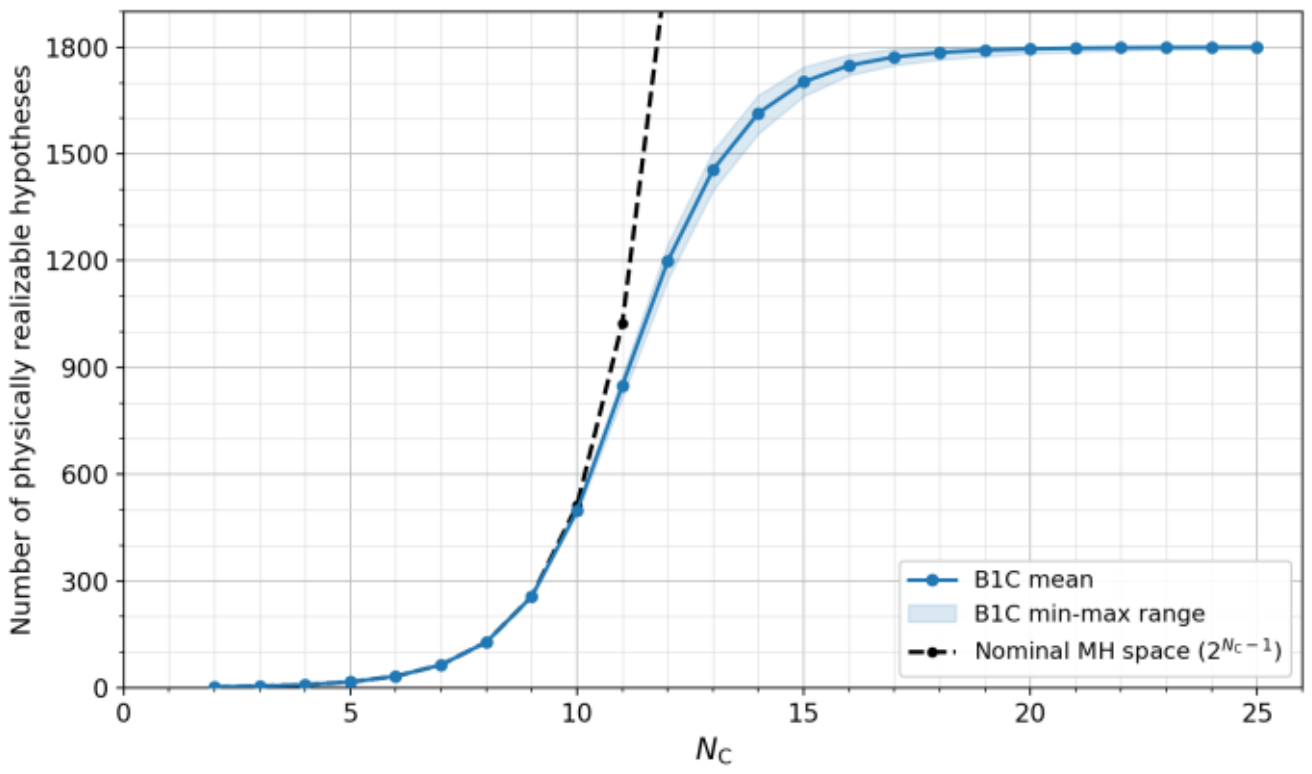

*Figure 9: Number of physically realizable hypotheses for BeiDou B1C secondary code family (mean and min-max range)*

global-sign normalization in Eq. (14). Galileo E1 illustrates the difference: its conventional characteristic length is 7, but different 7-chip windows such as 0111000 and 1000111 are negatives of one another and therefore represent the same acquisition hypothesis, as already noted in (Qiu et al., 2021). One additional chip is needed, giving $L_{\pm} = 8$.

Table 7 shows that global-sign ambiguity can change the phase-distinguishing length for several signals. Figure 2 and Figure 3 present the characteristic-length results for Pulsar X1/X5, while conventional characteristic lengths for Galileo E5, GPS L1C, and BeiDou B1C have been reported in the literature (Shivaramaiah et al., 2008; Di Grazia et al., 2023). Qiu et al. (2021) further considered the ambiguity between complementary subsequences. Once $N_C \geq L_{\pm}$, the MH result almost synchronizes the secondary code as well: a detected normalized hypothesis identifies a unique secondary-code phase, except for the unavoidable common-sign ambiguity already removed by the magnitude operation.

*Table 7. Conventional and sign-invariant characteristic lengths. For code families, entries are min/mean/max*

| Signal/family | $N_{\mathrm{S}}$ | $L$ | $L_{\pm}$ |
| --- | --- | --- | --- |
| GPS L5Q | 20 | 7 | 7 |
| Galileo E1C | 25 | 7 | 8 |
| Pulsar X1/X5 | 100 | 10 / 12.35 / 18 | 11 / 13.05 / 18 |
| Galileo E5 | 100 | 9 / 11.73 / 18 | 10 / 12.59 / 18 |
| GPS L1C | 1800 | 12 / 18.75 / 22 | 13 / 19.90 / 23 |
| BeiDou B1C | 1800 | 18 / 21.65 / 28 | 19 / 22.63 / 29 |

For L1C, the mean $L_{\pm}$ is approximately 15.24 for PRNs 1–63, versus 21.89 for PRNs 64–210. This reinforces the observation that the two construction groups have different properties.

### 4.3. Recursive traversal of the physically realizable hypotheses

Removing impossible hypotheses implies that ordinary Gray order cannot always be preserved because a missing intermediate hypothesis can force a transition involving several sign changes. However, the number of sign changes between two normalized hypotheses does not necessarily represent the minimum number of changes required, since each hypothesis is equivalent to its complete negative. The transition cost can be reduced further by exploiting the same global-sign ambiguity used in Section 3.1.

Each normalized hypothesis $\boldsymbol{h}$ represents both $\boldsymbol{h}$ and $-\boldsymbol{h}$, since the two produce coherent sums with identical magnitudes. The recursion is therefore not required to transition between the normalized representatives themselves, but can use whichever polarity of the next hypothesis requires fewer sign changes. The minimum transition distance between two hypotheses is thus the sign-invariant Hamming distance defined as

$$d_{\pm}(\boldsymbol{h}_i, \boldsymbol{h}_j) = \min\left(d_{\mathrm{H}}(\boldsymbol{h}_i, \boldsymbol{h}_j), N_{\mathrm{C}} - d_{\mathrm{H}}(\boldsymbol{h}_i, \boldsymbol{h}_j)\right). \tag{16}$$

where $d_{\mathrm{H}}(\boldsymbol{h}_i, \boldsymbol{h}_j)$ is the Hamming distance between $\boldsymbol{h}_i$ and $\boldsymbol{h}_j$, and $N_{\mathrm{C}} - d_{\mathrm{H}}(\boldsymbol{h}_i, \boldsymbol{h}_j)$ is the Hamming distance between $\boldsymbol{h}_i$ and $-\boldsymbol{h}_j$. While a Gray-code ordering requires consecutive sign patterns to differ by exactly one bit, the more general minimum-change ordering seeks to minimize the cumulative sign-invariant transition distance between successive hypotheses. It therefore accommodates transitions involving multiple sign changes when a unit-distance traversal is not possible.

Rather than always maintaining the coherent sum associated with the normalized hypothesis, the algorithm retains whichever polarity was selected at the preceding step. For each new hypothesis, either its direct or inverted representation is chosen to minimize the number of sign changes relative to the current representation. For example, two normalized hypotheses differing in $N_{\mathrm{C}} - 1$ positions have a sign-invariant distance of only one, and their coherent sums can be related by $\boldsymbol{y}_{\mathrm{new}} = -\boldsymbol{y}_{\mathrm{old}} \pm 2\boldsymbol{r}_k$. Instead of negating the running coherent sum, the algorithm computes and retains its opposite, $-\boldsymbol{y}_{\mathrm{new}} = \boldsymbol{y}_{\mathrm{old}} \mp 2\boldsymbol{r}_k$, requiring only one vector operation. Since both polarities produce the same magnitude, this result can be used directly for the next transition. Thus, a global-sign reversal

*Table 8. GPS L5Q recursive traversal example for* $N_{\mathrm{C}} = 4$

| Rank | Hypothesis | $d_{\pm}$ | Cumulative operations |
| --- | --- | --- | --- |
| 1 | 0000 | 0 | 3 |
| 2 | 0001 | 1 | 4 |
| 3 | 0011 | 1 | 5 |
| 4 | 0010 | 1 | 6 |
| 5 | 0110 | 1 | 7 |
| 6 | 0111 | 1 | 8 |
| 7 | 0101 | 1 | 9 |
| 8 | 0100 | 1 | 10 = $C_{\mathrm{MH}}$ |

*Table 9. GPS L5Q recursive traversal example for* $N_{\mathrm{C}} = 5$

| Rank | Hypothesis | $d_{\pm}$ | Cumulative operations |
| --- | --- | --- | --- |
| 1 | 00000 | 0 | 4 |
| 2 | 00001 | 1 | 5 |
| 3 | 00011 | 1 | 6 |
| 4 | 00010 | 1 | 7 |
| 5 | 00110 | 1 | 8 |
| 6 | 00111 | 1 | 9 |
| 7 | 00101 | 1 | 10 |
| 8 | 00100 | 1 | 11 |
| 9 | 01100 | 1 | 12 |
| 10 | 01101 | 1 | 13 |
| 11 | 01111 | 1 | 14 |
| 12 | 01110 | 1 | 15 |
| 13 | 01010 | 1 | 16 |
| 14 | 01011 | 1 | 17 |
| 15 | 01001 | 1 | 18 = $C_{\mathrm{MH}}$ |

*Table 10. GPS L5Q recursive traversal example for* $N_{\mathrm{C}} = 6$. * *denotes hypotheses where the inverted sign version was used*

| Rank | Hypothesis | $d_{\pm}$ | Cumulative operations |
| --- | --- | --- | --- |
| 1 | 000001 | 0 | 5 |
| 2 | 001001 | 1 | 6 |
| 3 | 011001 | 1 | 7 |
| 4 | 011000 | 1 | 8 |
| 5 | 011010 | 1 | 9 |
| 6 | 001010 | 1 | 10 |
| 7 | 010101* | 1 | 11 |
| 8 | 010100 | 1 | 12 |
| 9 | 000100 | 1 | 13 |
| 10 | 000000 | 1 | 14 |
| 11 | 011111* | 1 | 15 |
| 12 | 001111 | 1 | 16 |
| 13 | 001101 | 1 | 17 |
| 14 | 000010* | 2 | 19 |
| 15 | 010011 | 2 | 21 |
| 16 | 010110 | 2 | 23 |
| 17 | 001110 | 2 | 25 |
| 18 | 011100 | 2 | 27 |
| 19 | 000111* | 2 | 29 = $C_{\mathrm{MH}}$ |

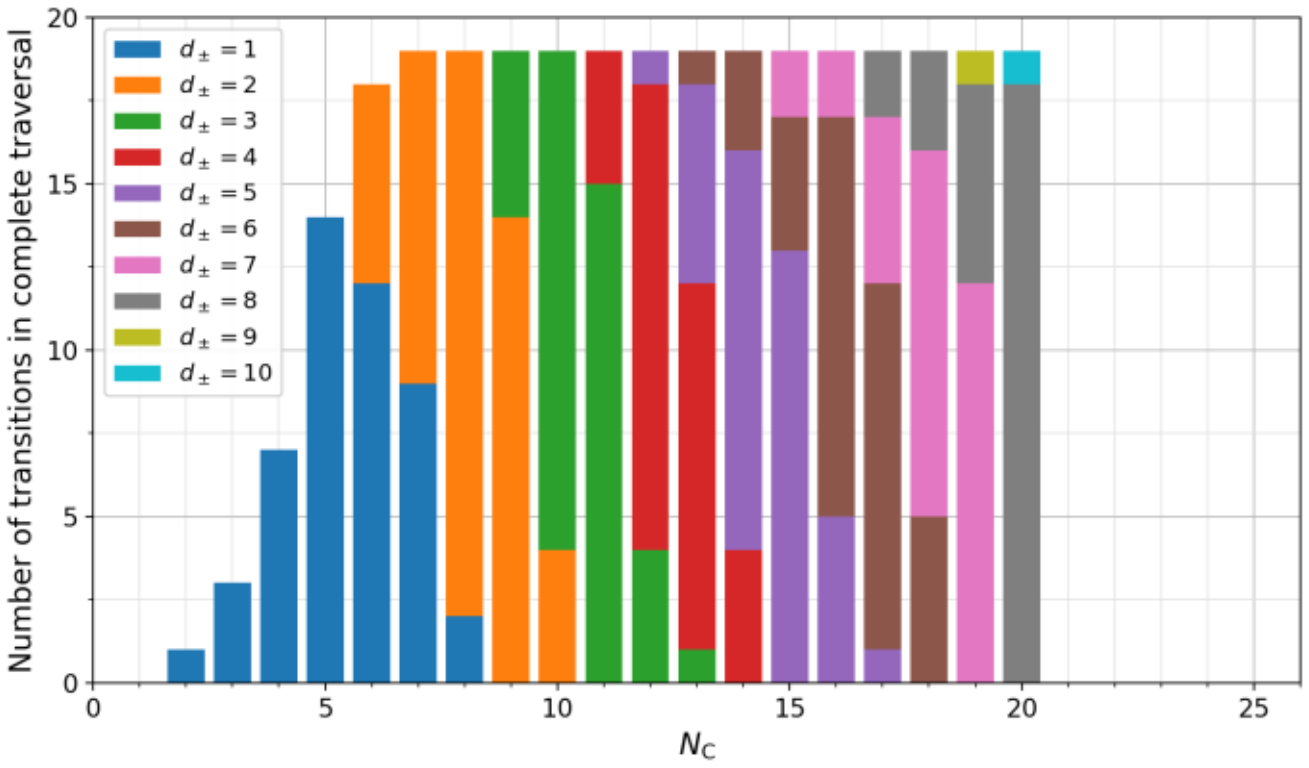

*Figure 10: Transition-distance distribution for GPS L5Q secondary code*

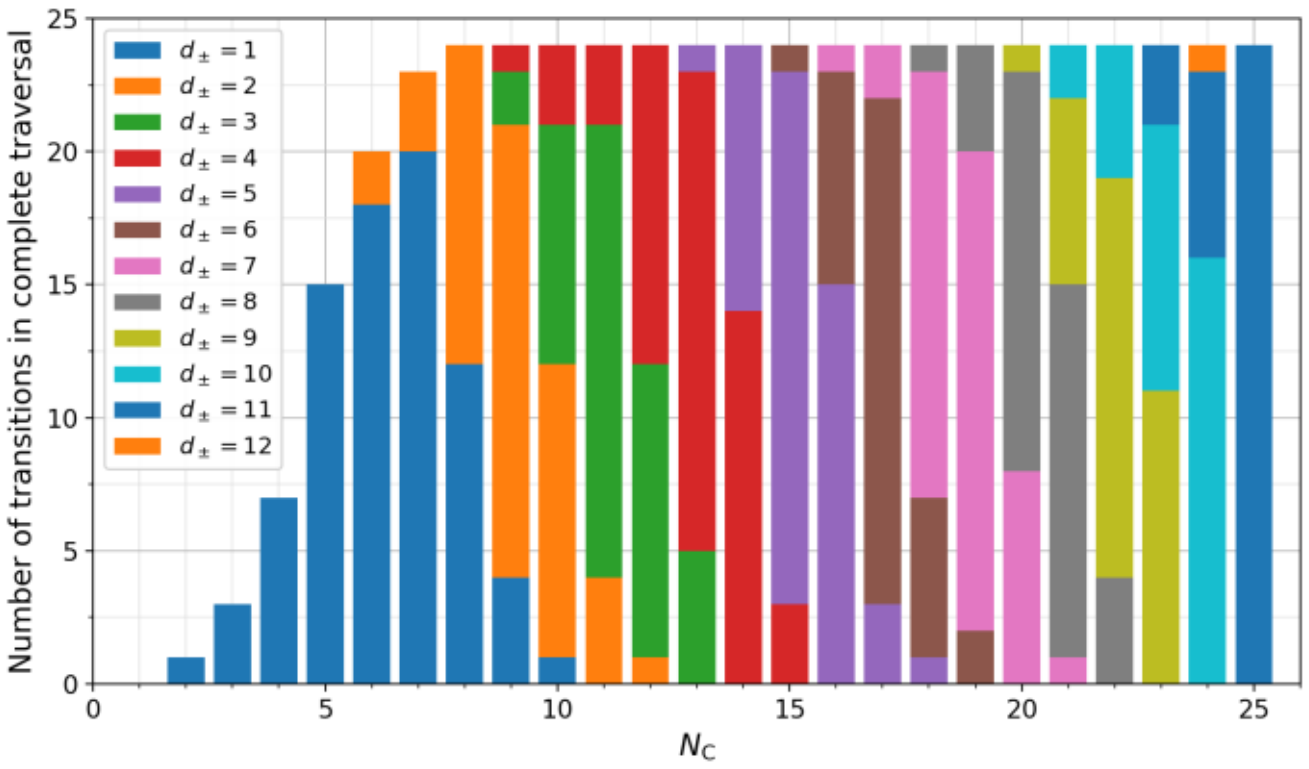

*Figure 11: Transition-distance distribution for Galileo E1C secondary code*

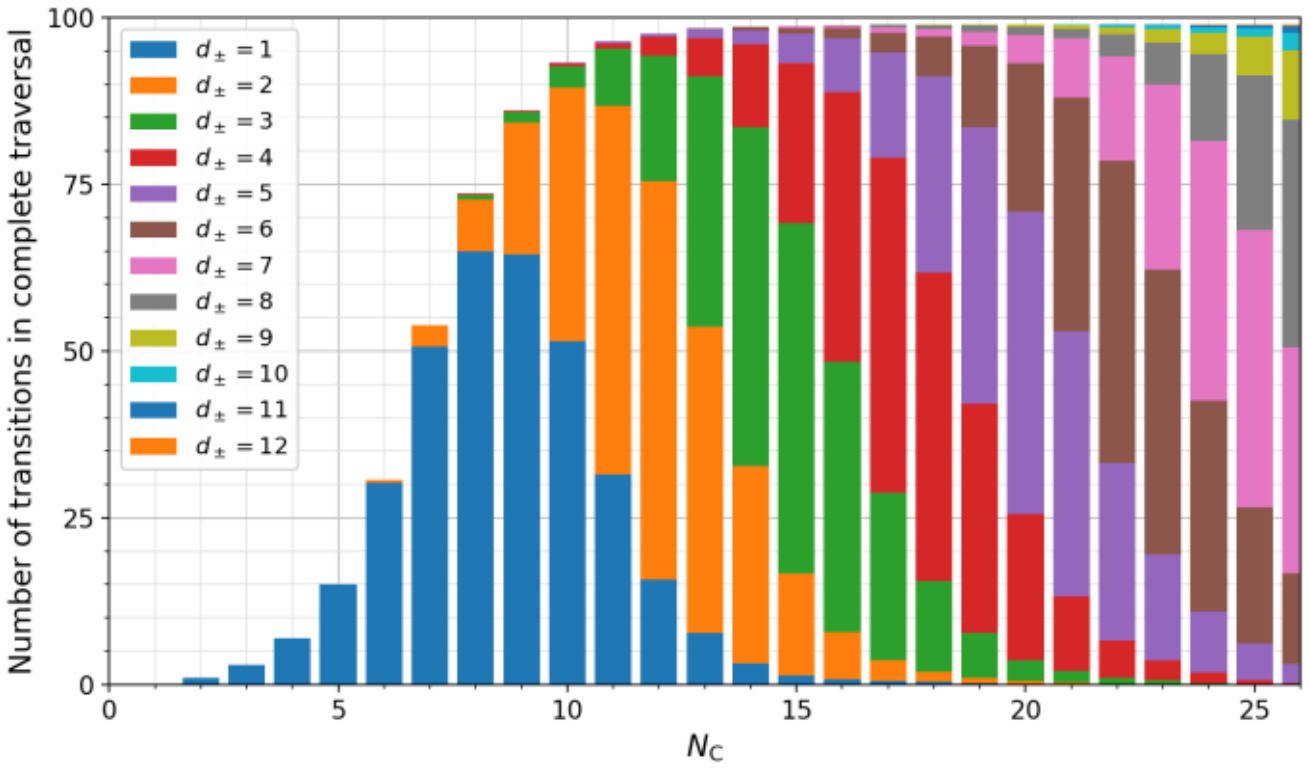

*Figure 12: Mean transition-distance distribution for Pulsar X1/X5 secondary code family*

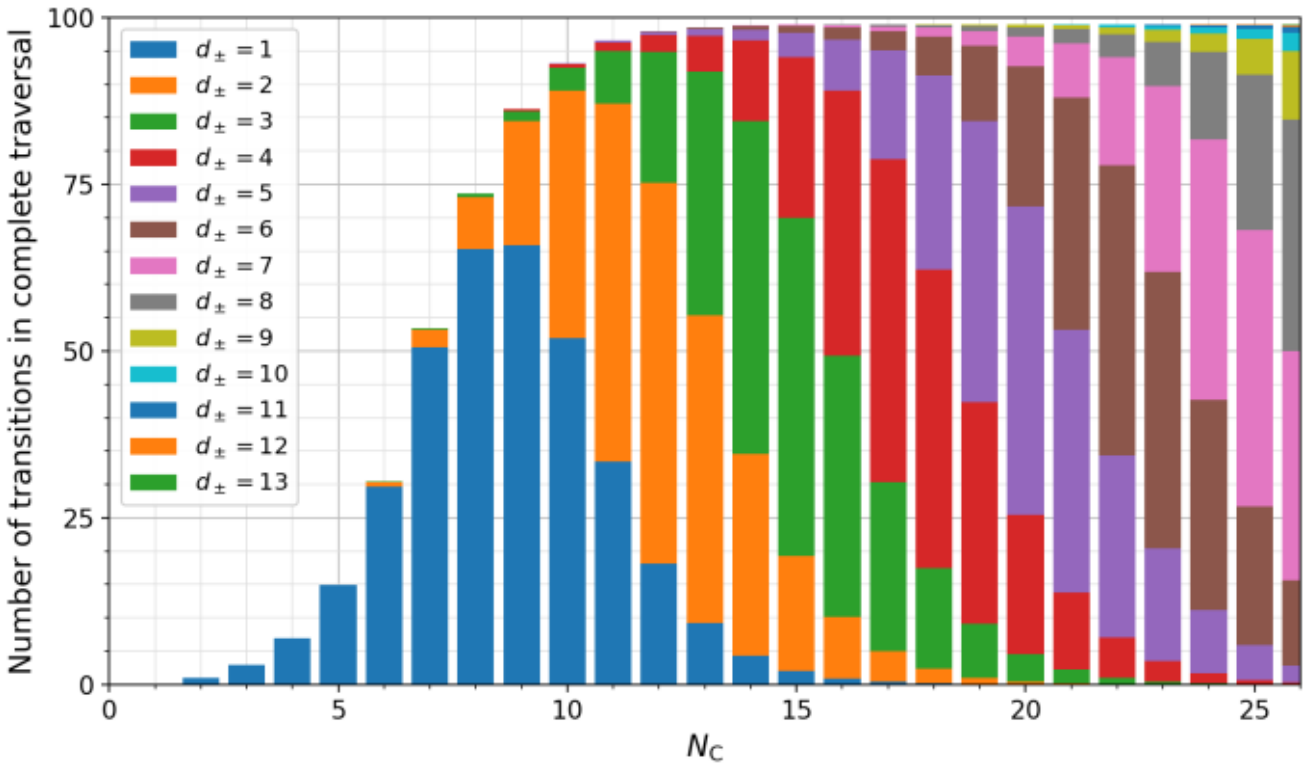

*Figure 13: Mean transition-distance distribution for Galileo E5 pilot secondary code family*

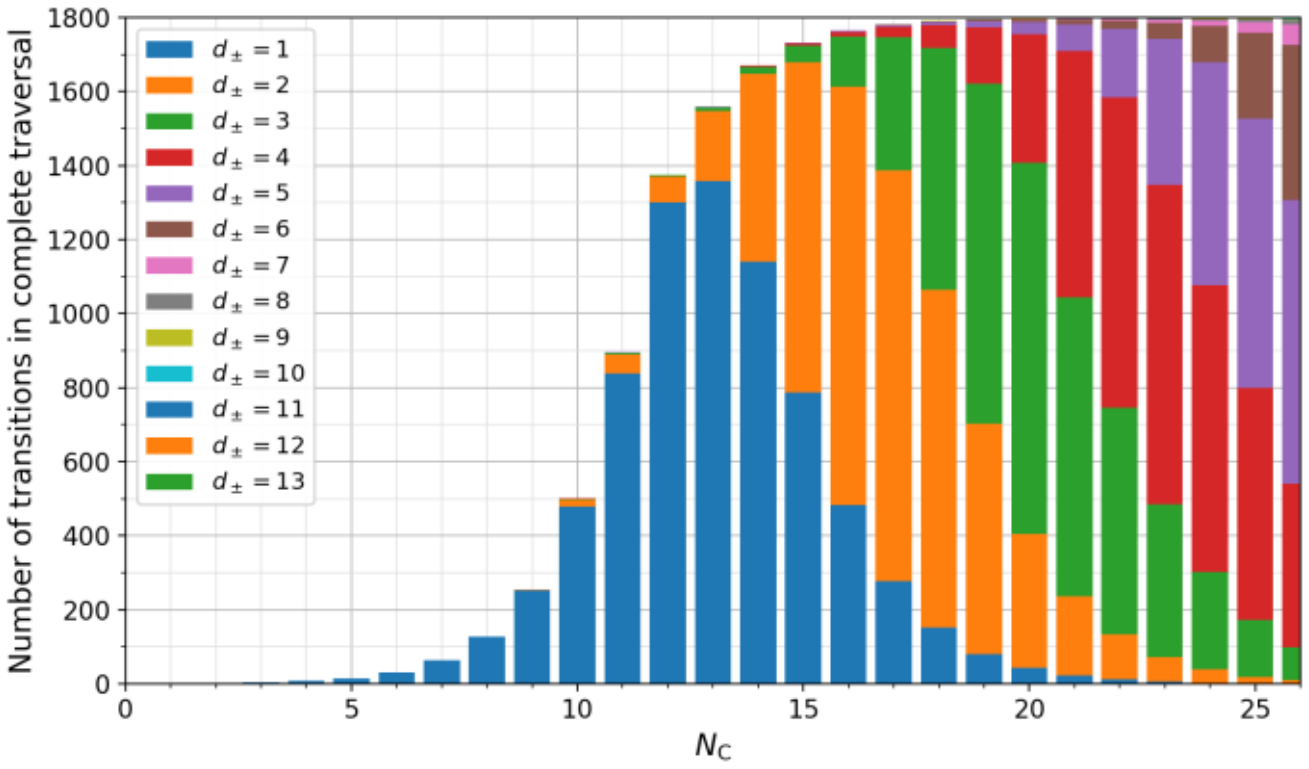

*Figure 14: Mean transition-distance distribution for GPS L1C secondary code family*

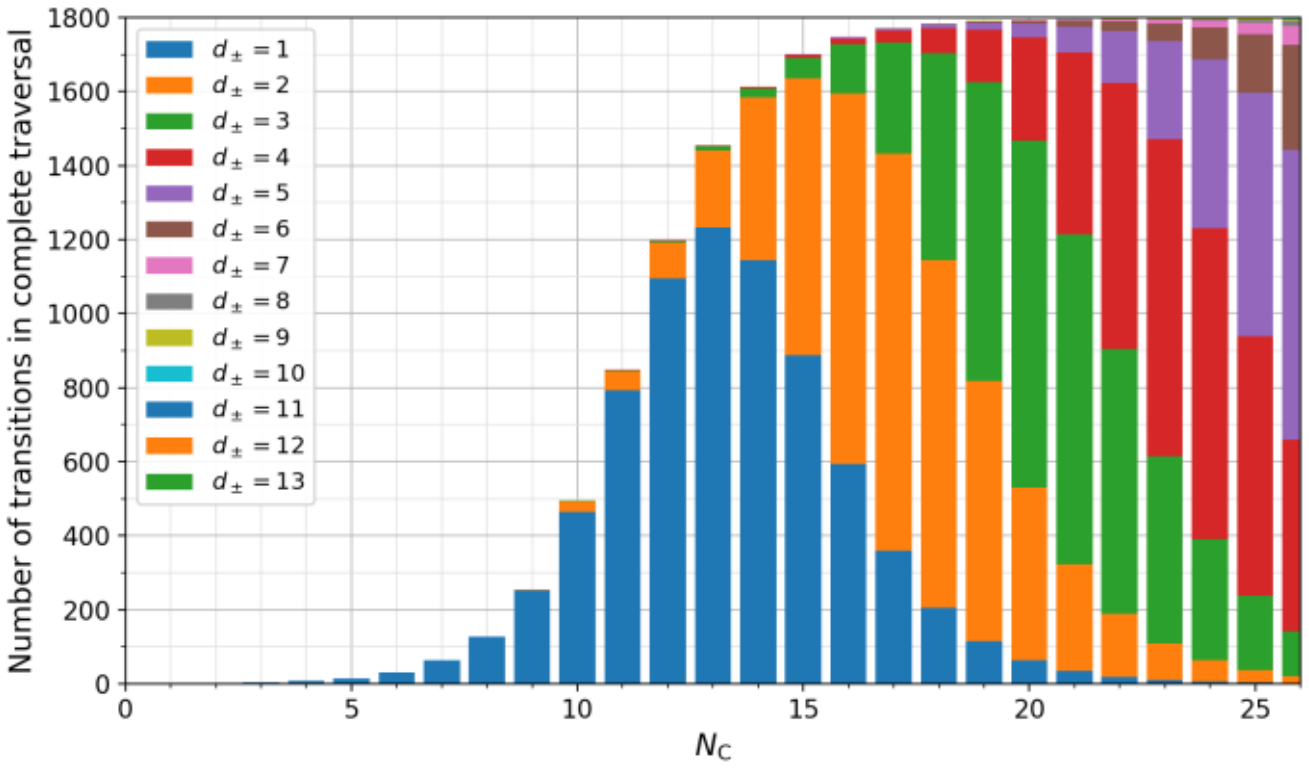

*Figure 15: Mean transition-distance distribution for BeiDou B1C secondary code family*

introduces no additional arithmetic cost, and each transition requires only $d_\pm$ vector additions/subtractions.

For an ordered set of $N_{\mathrm{RH}}$ physically realizable hypotheses, the first coherent vector requires $N_{\mathrm{C}} - 1$ additions/subtractions. Every subsequent hypothesis costs its sign-invariant distance from the previous hypothesis. The complete sweep therefore requires

$$C_{\mathrm{MH}} = (N_{\mathrm{C}} - 1) + \sum_{k=2}^{N_{\mathrm{RH}}} d_\pm(\boldsymbol{h}_{k-1}, \boldsymbol{h}_k). \tag{17}$$

The absolute lower bound is $N_{\mathrm{C}} + N_{\mathrm{RH}} - 2$ because distinct hypotheses must differ by at least one sign. A full Gray space attains this bound, and so does any sparse set whose hypotheses can be ordered such that every consecutive pair differs by only one sign.

Minimizing the complete-sweep cost therefore amounts to finding a short path through the physically realizable hypotheses under $d_\pm$. This ordering is determined offline for each secondary code and $N_{\mathrm{C}}$, and the resulting transition sequence is stored for receiver use. Exact combinatorial optimization can be applied for small sets; for the larger code families considered here, a practical nearest-neighbor traversal is used. Because the resulting traversal depends on its starting hypothesis, all possible starting hypotheses are tested, and the ordering with the lowest complete-sweep cost is retained. The resulting operation counts are therefore directly achievable upper bounds.

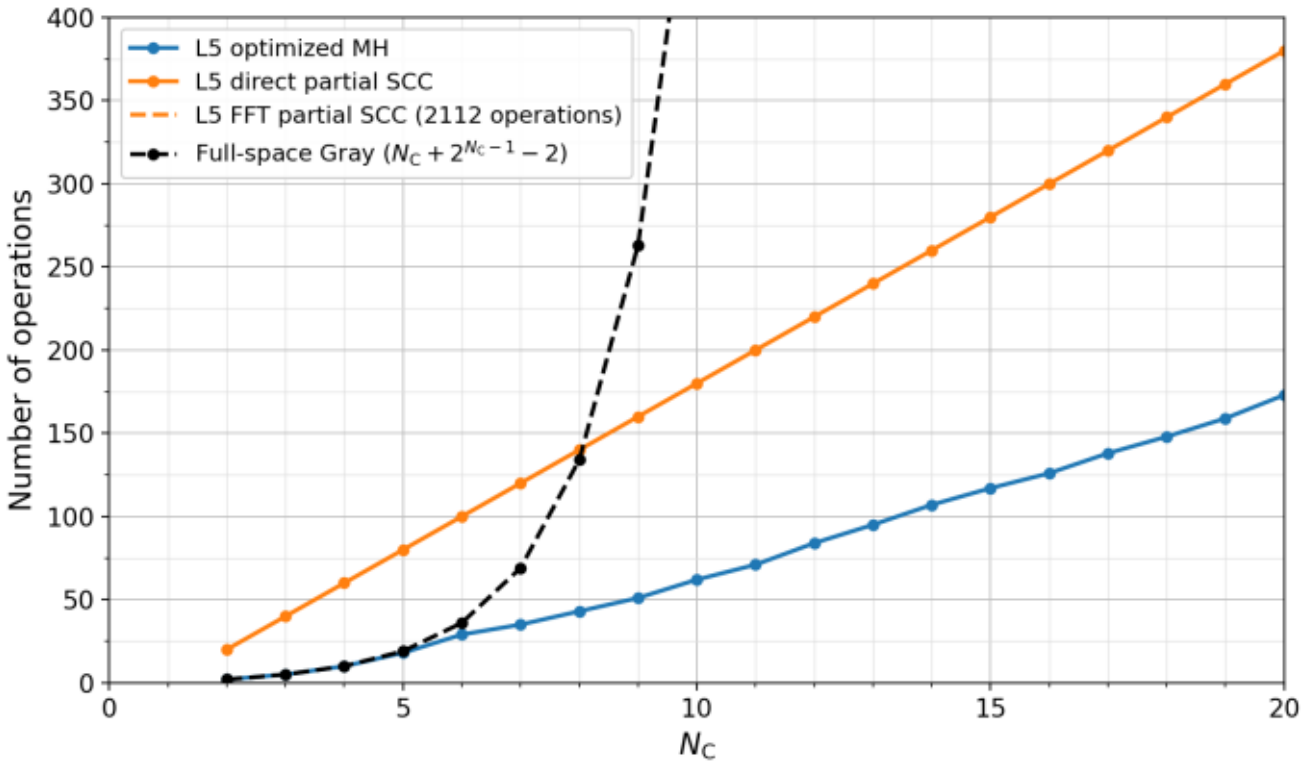

*Figure 16: Operation counts for GPS L5Q*

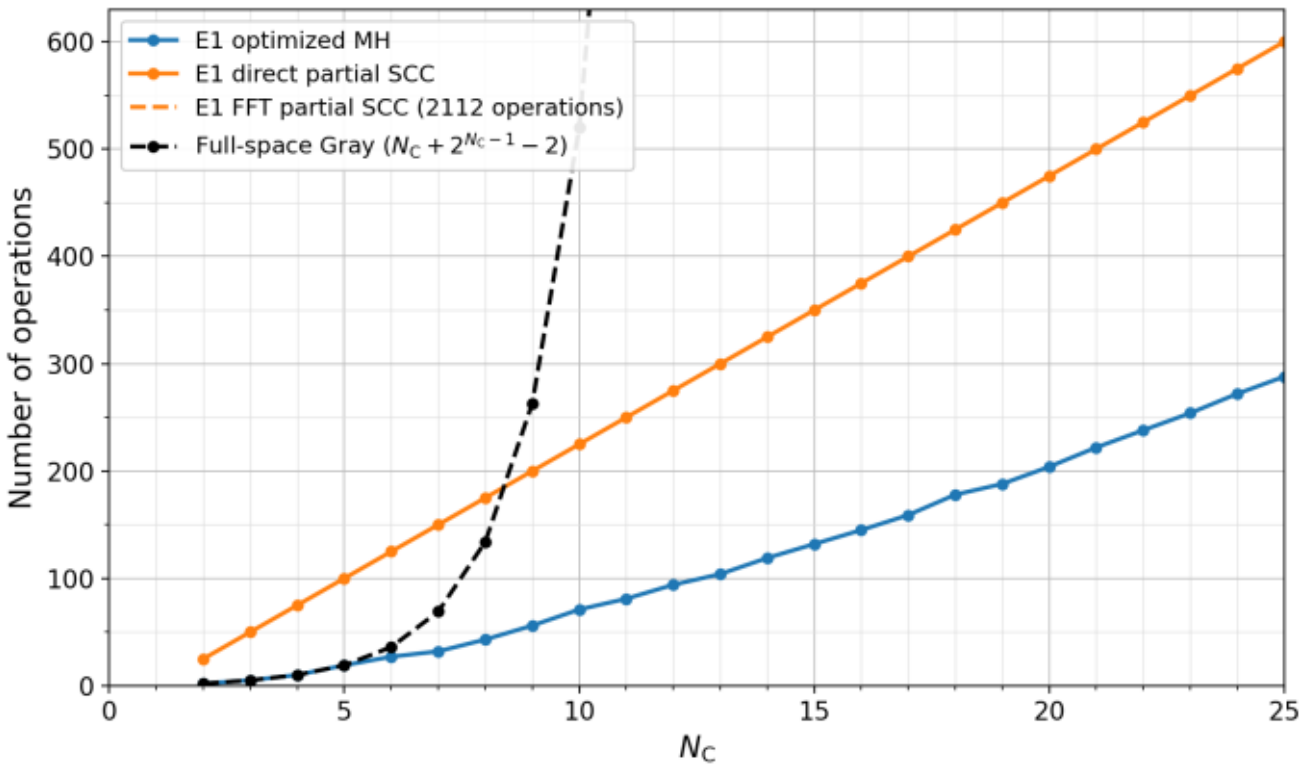

*Figure 17: Operation counts for Galileo E1C*

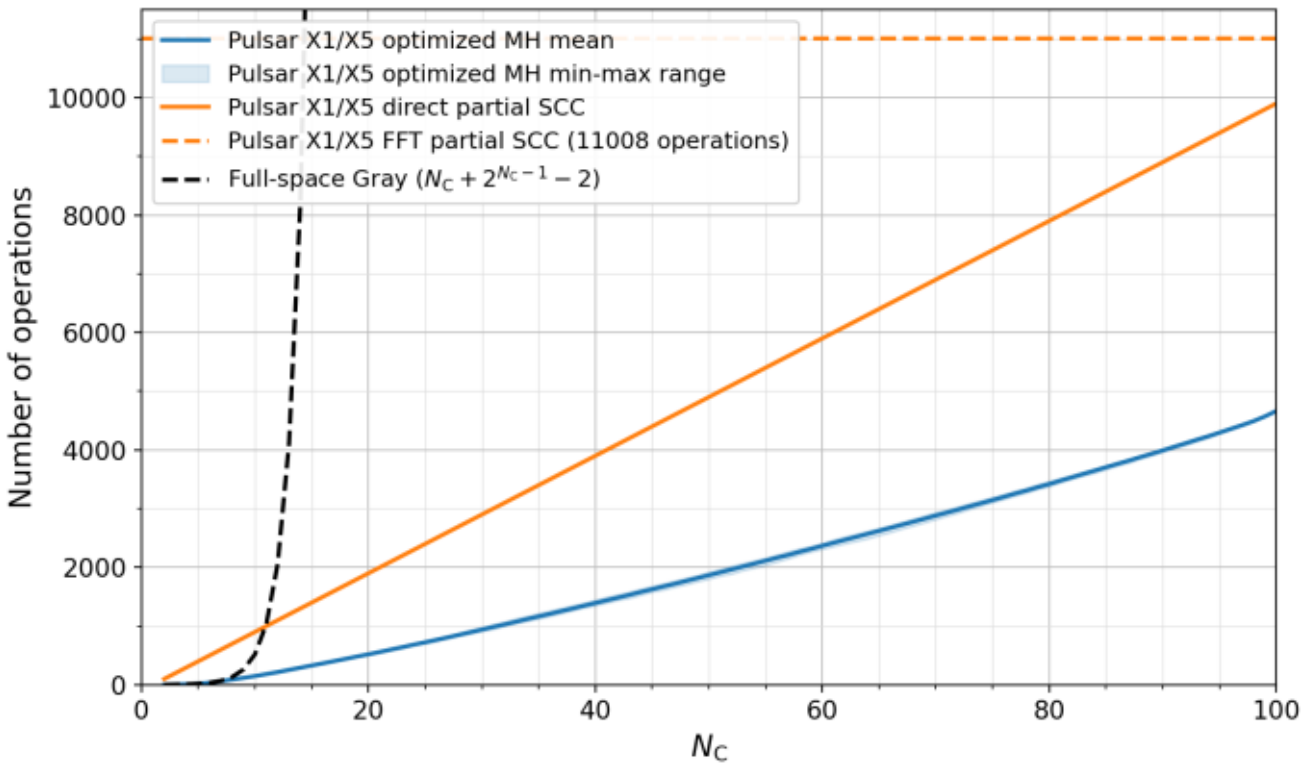

*Figure 18: Operation counts for Pulsar X1/X5*

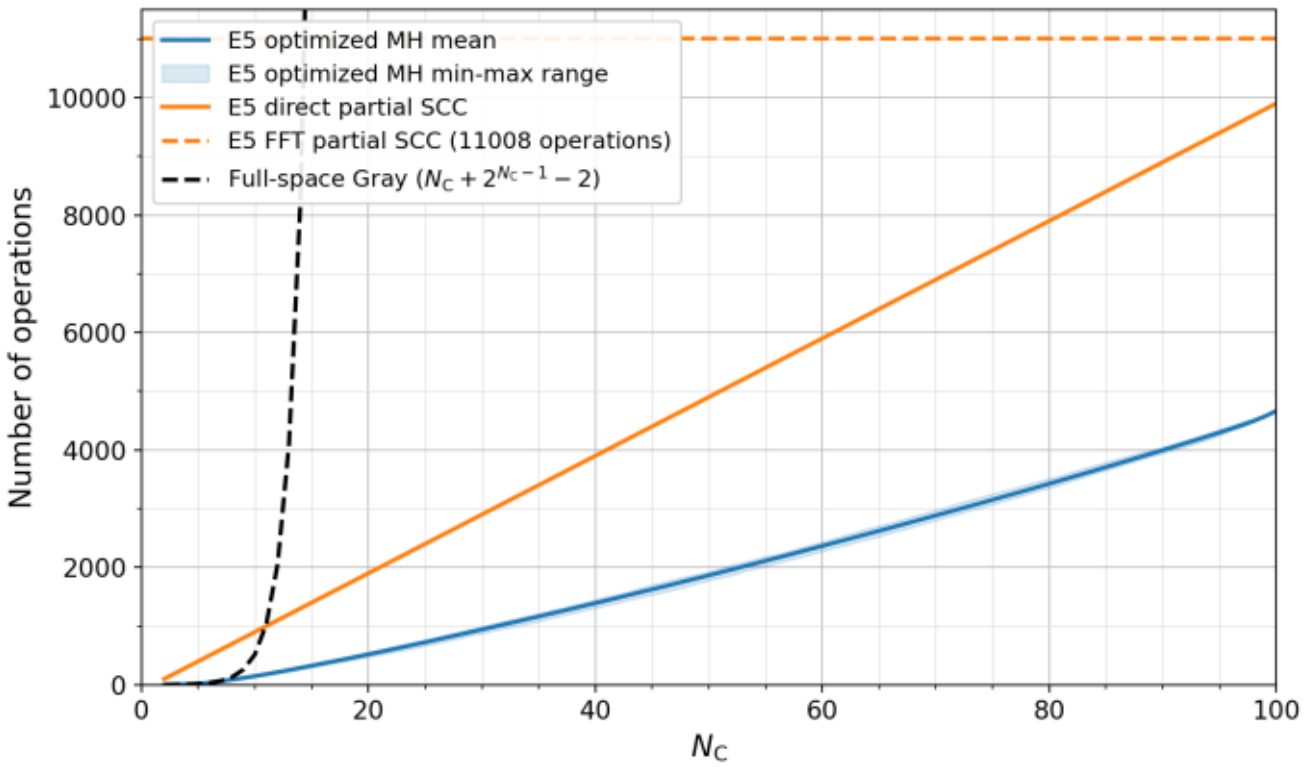

*Figure 19: Operation counts for Galileo E5*

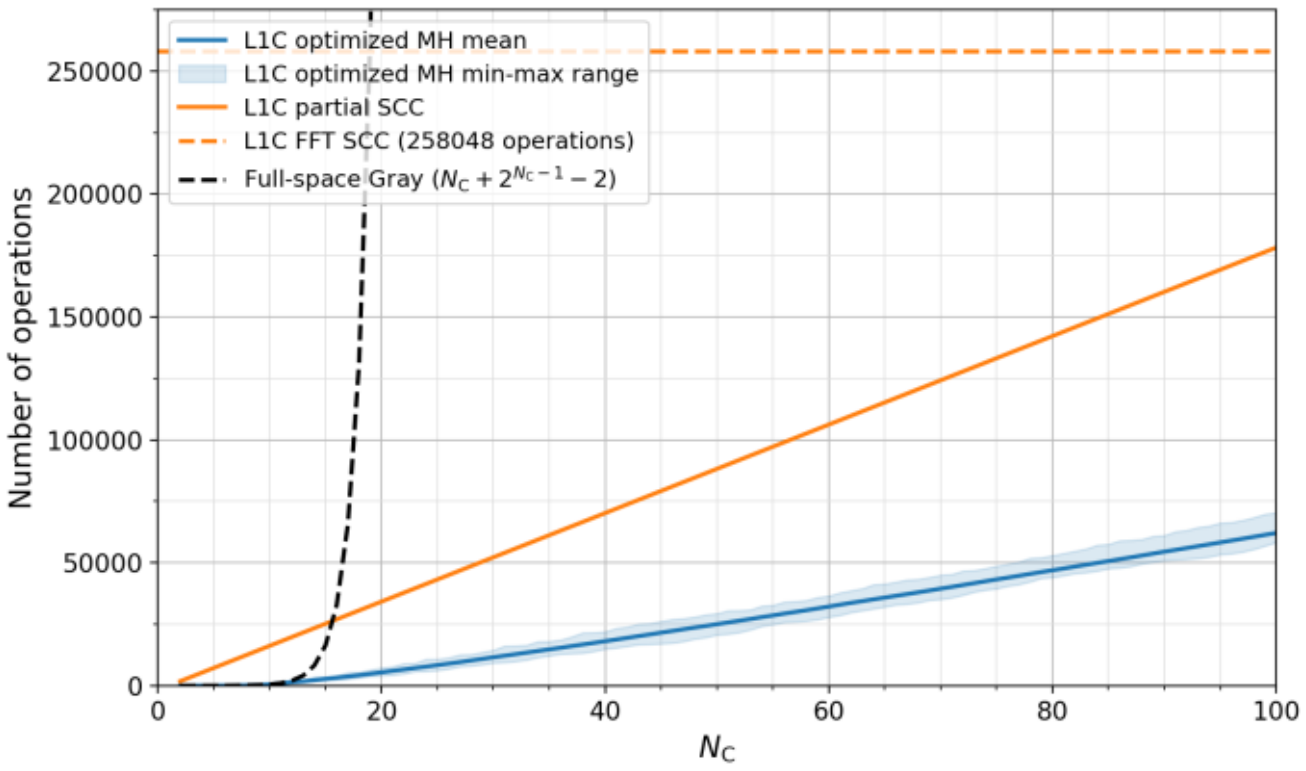

*Figure 20: Operation counts for GPS L1C*

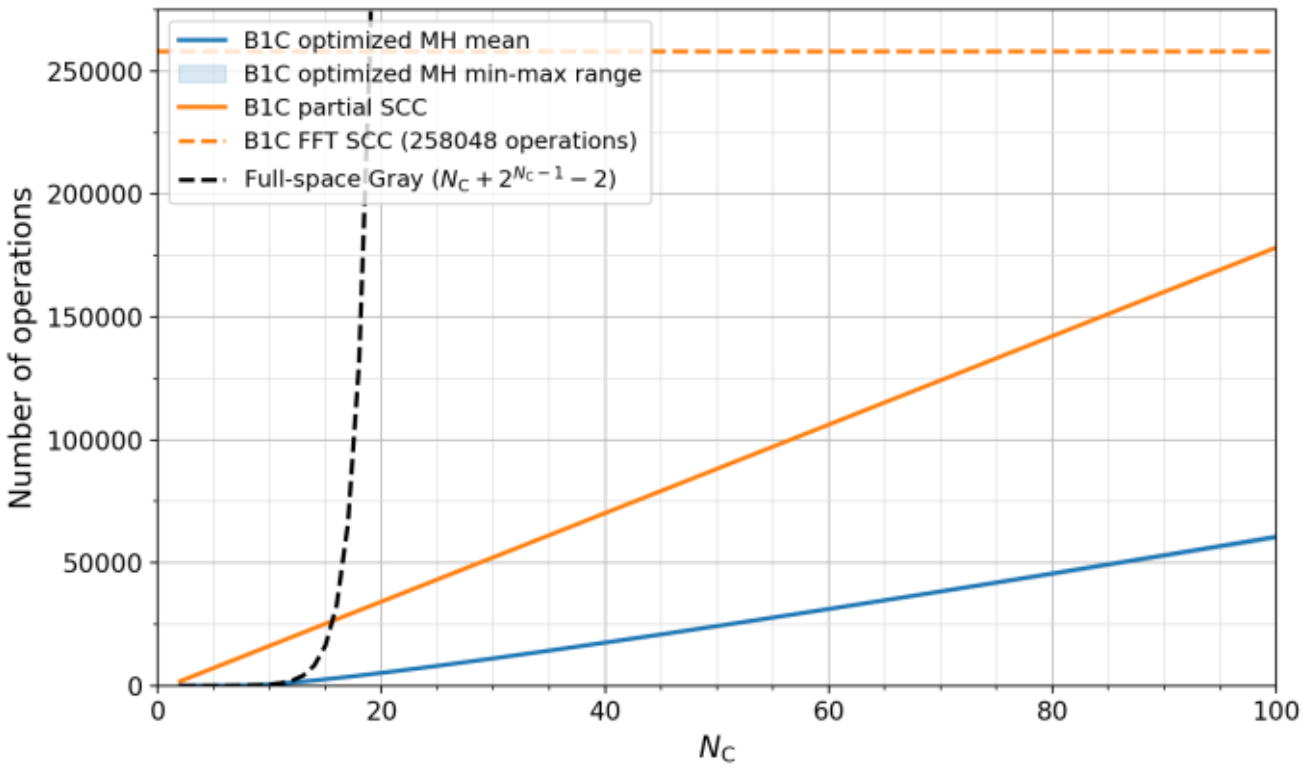

*Figure 21: Operation counts for BeiDou B1C*

Table 8 to Table 10 provide the details of the hypothesis order, distance and cumulative operations for a few $N_C$ values with the L5Q secondary code. At $N_C = 4$, the complete eight-hypothesis Gray space is present and every transition has $d_{\pm} = 1$. At $N_C = 5$, as observed in Section 4.1, one of the 16 nominal hypotheses is absent, but the 15 physically realizable hypotheses still admit a unit-distance path, so the Gray lower bound remains attainable. At $N_C = 6$, only 19 of the nominal 32 hypotheses remain, and a unit-distance path is no longer available, as already observed in Section 4.1; thus, several transitions have $d_{\pm} = 2$.

Figure 10 to Figure 15 illustrate how the transition-distance distribution evolves with $N_C$. Each bar contains the $N_{\mathrm{RH}} - 1$ transitions of one complete traversal, split by transition distance. The L5Q and E1C plots show individual codes, whereas the other plots show the mean transition distribution across their code families. At short coherent spans, unit-distance transitions dominate, consistent with conventional Gray-code ordering. As the physically realizable hypothesis space becomes sparse, transitions involving two or more sign changes progressively appear, and their contribution increases with $N_C$. Once the number of hypotheses saturates, the total number of transitions remains constant, while their distribution continues shifting toward larger distances. This general behavior is observed across all analyzed signals.

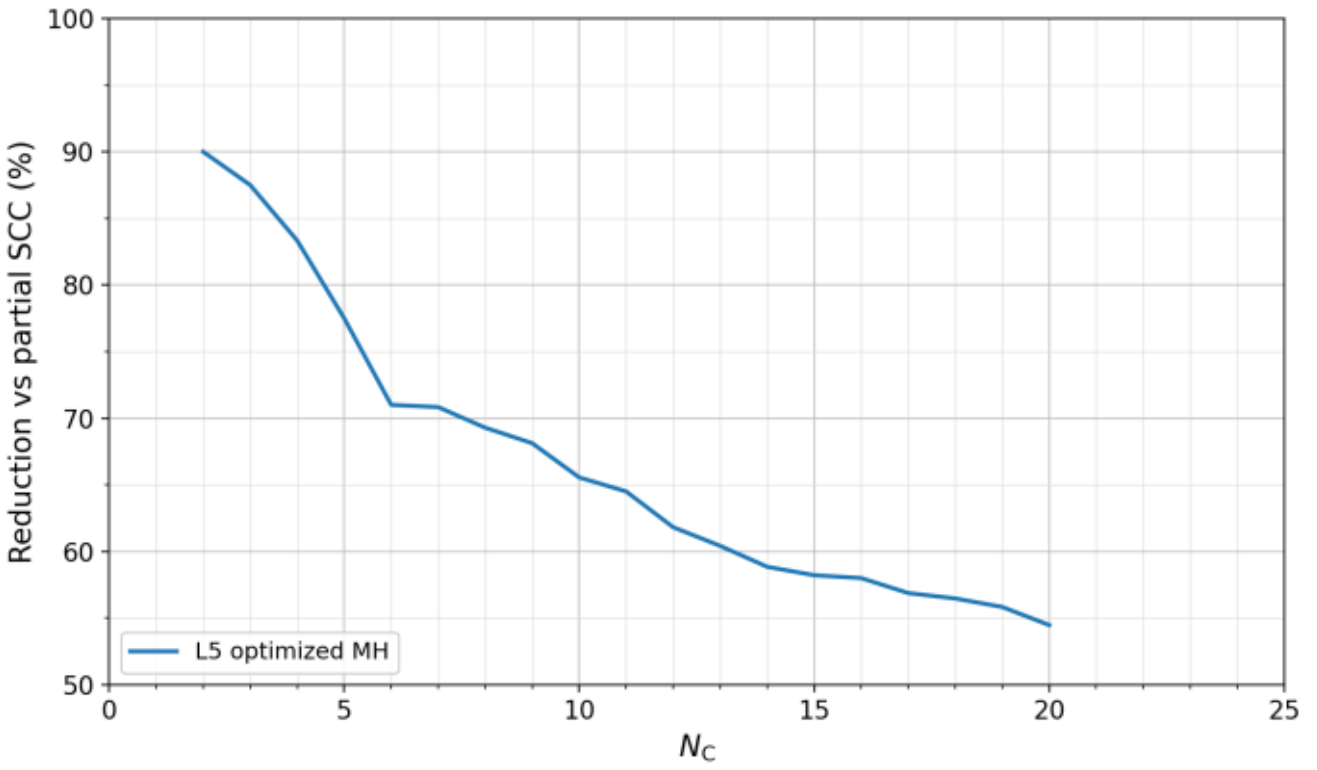

*Figure 22: Operation reduction of optimized MH relative to partial SCC for GPS L5Q*

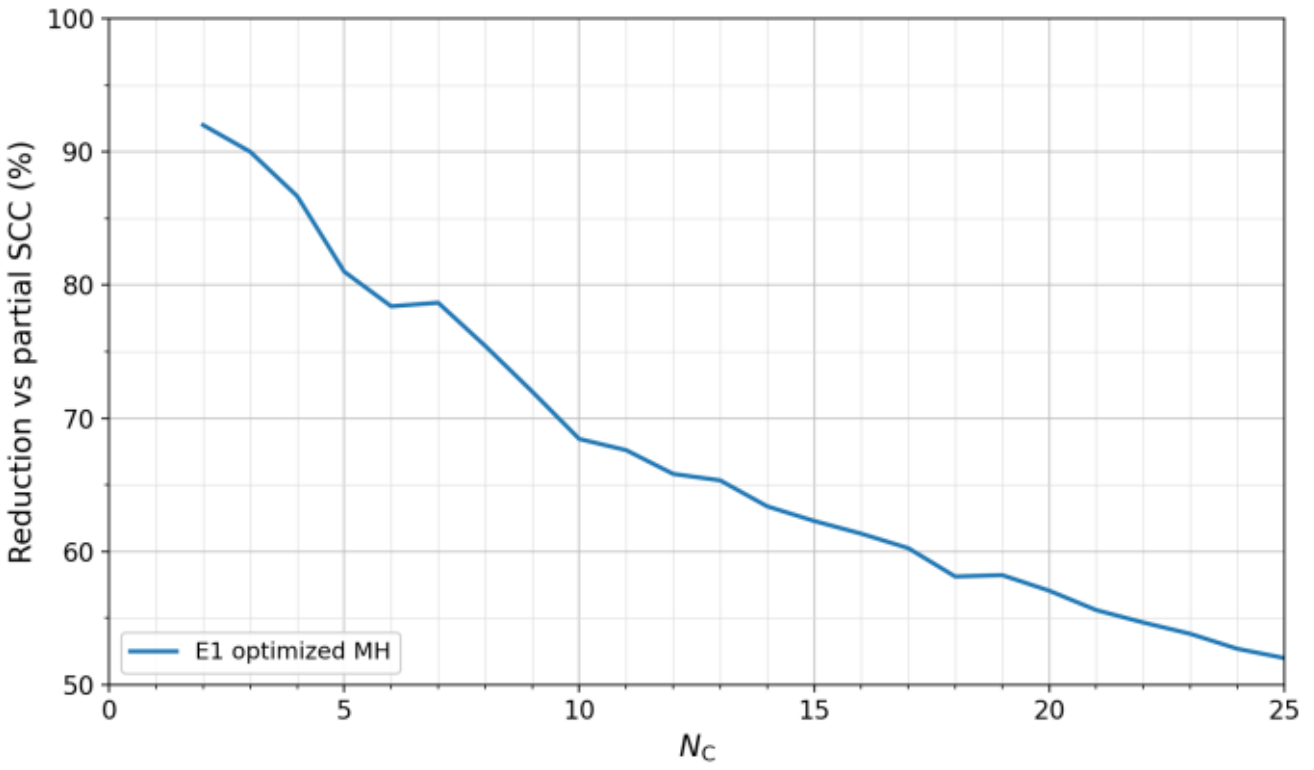

*Figure 23: Operation reduction of optimized MH relative to partial SCC for Galileo E1C*

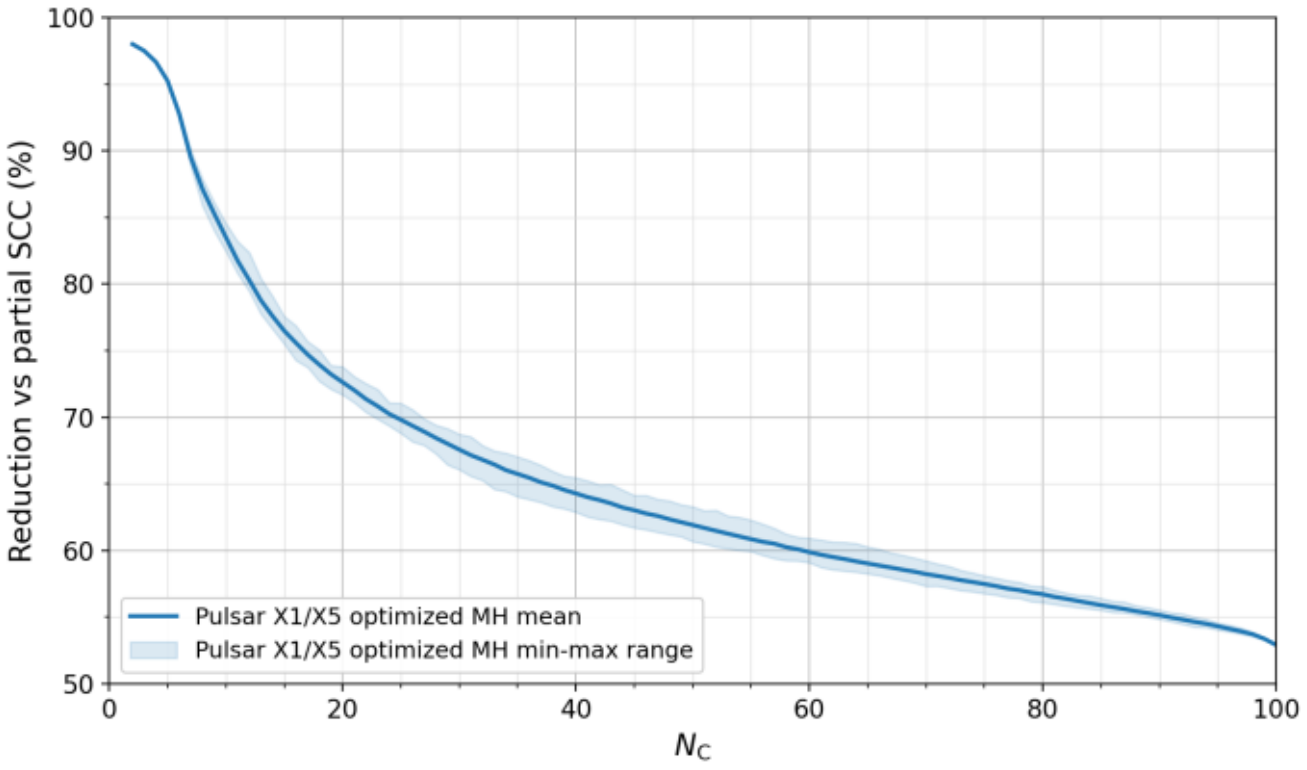

*Figure 24: Operation reduction of optimized MH relative to partial SCC for Pulsar X1/X5*

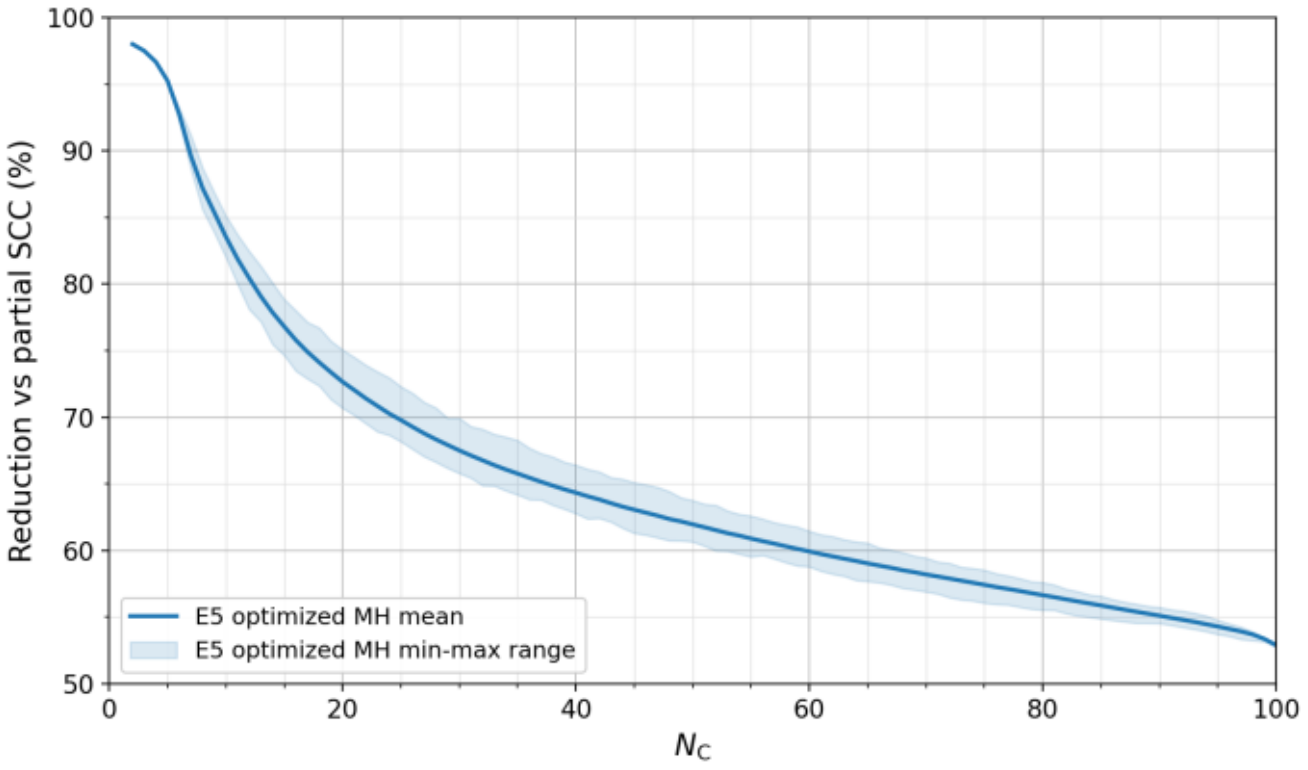

*Figure 25: Operation reduction of optimized MH relative to partial SCC for Galileo E5*

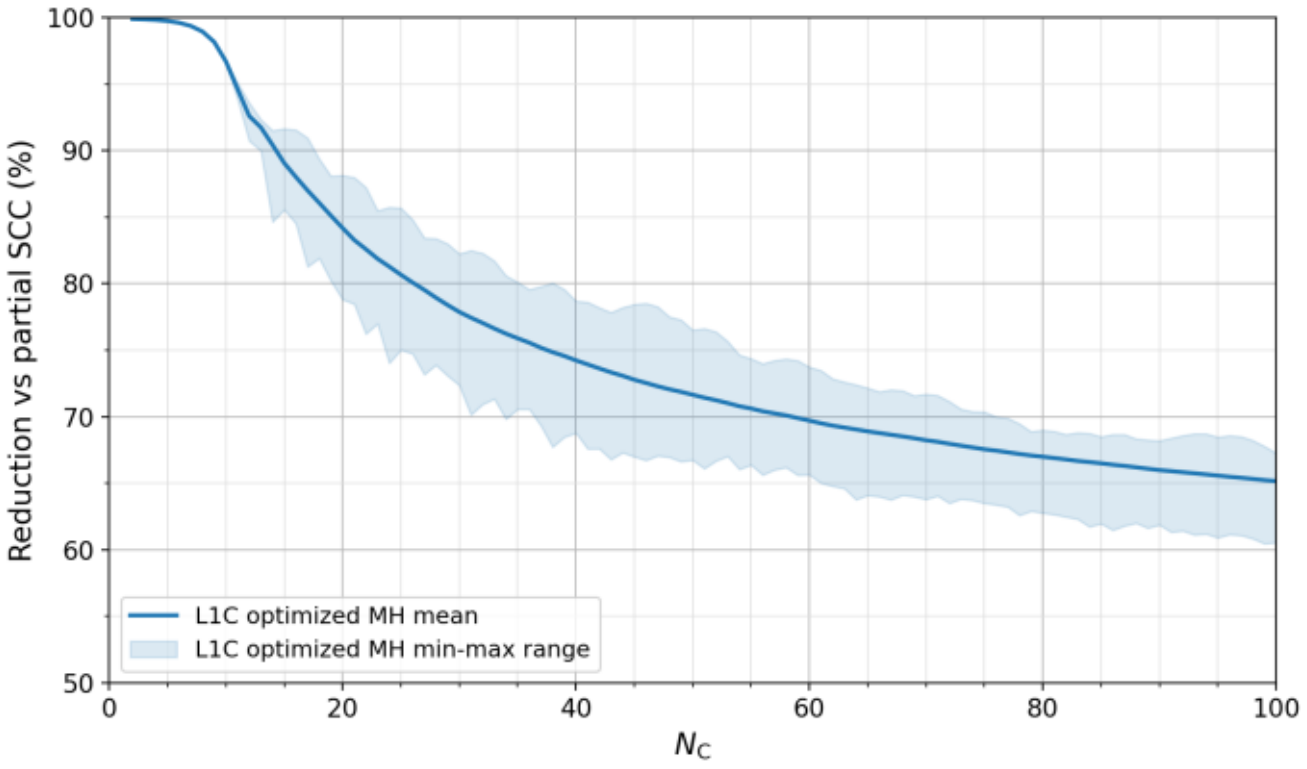

*Figure 26: Operation reduction of optimized MH relative to partial SCC for GPS L1C*

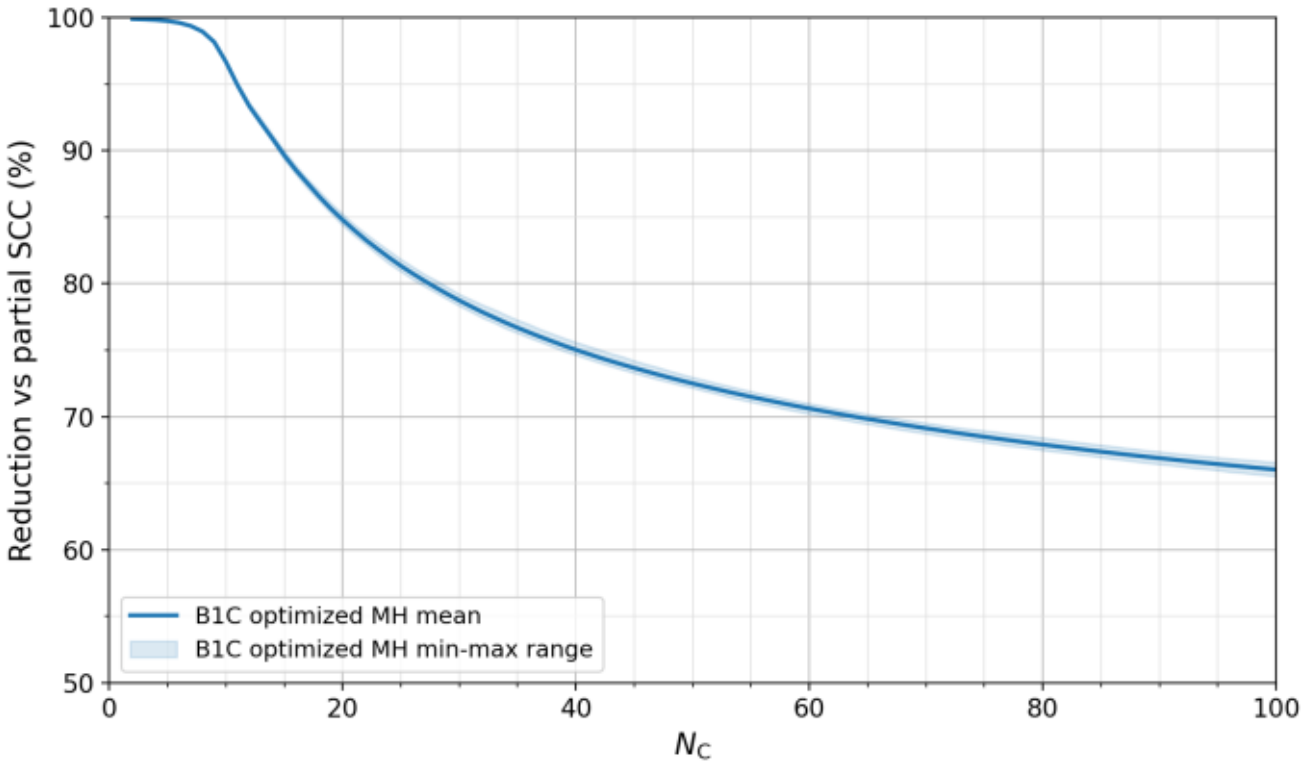

*Figure 27: Operation reduction of optimized MH relative to partial SCC for BeiDou B1C*

These results complement the hypothesis-count analysis of Section 4.1. While that analysis determines how many distinct hypotheses must be evaluated, the transition-distance distributions characterize the arithmetic cost of moving between them. Together, they provide the basis for evaluating the total complexity of recursive MH processing in Section 5.

### 4.4. Role of hypothesis occurrence probability

Different physically realizable hypotheses can occur with different frequencies, as illustrated in Table 4 to Table 6. For short coherent spans, the same normalized hypothesis can correspond to several secondary-code phases, whereas this multiplicity progressively disappears as $N_C$ increases. The resulting occurrence counts provide precomputed probabilities that can be used to prioritize certain hypotheses and potentially reduce the expected work before detection in the signal-containing cell when early termination is permitted.

In the practical ordering algorithm, hypothesis occurrence probabilities are used only as secondary criteria. During the greedy nearest-neighbor traversal, if several remaining hypotheses have the same minimum transition distance $d_{\pm}$, the hypothesis with the largest occurrence count is selected.

Furthermore, when several traversals achieve the same minimum complete-sweep cost, their orderings are compared based on the average number of operations required to reach the correct hypothesis. For each ordering, this average is calculated by weighting the cumulative operation count at each hypothesis by its occurrence probability. The ordering with the lowest average is retained. This favors earlier evaluation of more probable hypotheses without increasing the complete-sweep arithmetic cost.

This procedure preserves the primary objective of minimizing complete-sweep arithmetic cost while using the available probabilities as a secondary criterion. It does not guarantee the globally minimum expected cost over all possible orderings, since the traversal itself is generated with a nearest-neighbor heuristic. A receiver implementation targeting a particular signal could apply a more sophisticated offline ordering optimization if required.

# 5. ARITHMETIC COMPLEXITY RESULTS

## 5.1. Complete operation-count curves

Figure 16 to Figure 21 combine the two effects quantified in Section 4: the number of physically realizable hypotheses and the cost of transitions between them. The optimized MH curves use Eq. (17), the partial-SCC curves use Eq. (2), and the black reference gives the complete full-space Gray cost from Eq. (13). For Pulsar, E5, L1C and B1C families, the family mean and min-max envelope are shown. The adopted FFT partial SCC model from Eq. (4) is also included as an alternative implementation reference.

For L5Q and E1C, the optimized MH cost initially follows the complete Gray curve because every nominal hypothesis is physically realizable. It separates once impossible patterns appear. The same behavior occurs for Pulsar and E5, but their longer secondary codes allow the sparse regime to extend over a much larger range. Likewise for L1C and B1C.

A noticeably larger min-max range is again observed for GPS L1C, due to the two construction groups for PRNs 1–63 and PRNs 64–210. They vary not only in their realizable hypotheses but also in the transition distances between their realizable hypotheses.

## 5.2. Reduction relative to direct partial SCC

Figure 22 to Figure 27 show the same comparison as a percentage reduction, computed as $100(1 - C_{\mathrm{MH}}/C_{\mathrm{SCC,D}})$. The particularly large reductions observed at short coherent spans should be interpreted with caution. As discussed in Section 2.3, direct partial SCC evaluates all $N_{\mathrm{S}}$ secondary-code phases even when several produce identical or sign-inverted hypotheses. These reductions therefore partly reflect the elimination of redundant computations that could also be avoided in an optimized SCC implementation.

As $N_{\mathrm{C}}$ increases, the percentage reduction progressively decreases for all analyzed signals, but substantial savings remain even after the number of realizable hypotheses saturates, with more than 50 % reduction. These results demonstrate that the computational advantage is not limited to eliminating redundant hypotheses, but also results from the recursive reuse of coherent correlation results.

The reductions are measured relative to direct partial SCC. For the longest secondary codes, FFT-based SCC provides an alternative that can eventually become more efficient than optimized MH. Under the adopted arithmetic model, this occurs at approximately $N_{\mathrm{C}} = 343$ for GPS L1C and $N_{\mathrm{C}} = 346$ for BeiDou B1C, considering the family-mean operation counts.

## 5.3. Approximate complexity model

For receiver budgeting, it is useful to have a compact approximation of the computational complexity instead of a lookup table for every $N_{\mathrm{C}}$. As shown in Section 4, different regimes were observed for the number of physically realizable hypotheses and the recursive MH operation count.

In the first regime, the physically realizable hypothesis set contains the complete nominal space, and the operation count is exactly given by the full-space Gray-code expression in Eq. (13). This remains valid up to the signal-dependent value reported in the second column of Table 11.

Beyond this initial regime, both the number of physically realizable hypotheses and the transition distances between them determine the computational complexity. It can be observed that the operation count follows approximately a linear trend.

The approximately linear behavior observed at longer coherent integration spans can be understood from the saturation of the realizable hypothesis count. Once $N_{\mathrm{RH}} = N_{\mathrm{S}}$, increasing $N_{\mathrm{C}}$ no longer creates additional hypotheses, while the transition distances between the existing hypotheses continue to increase with the coherent integration length. The resulting operation count therefore grows approximately linearly.

However, a simple linear approximation cannot accurately represent the complete evolution, particularly near the departure from the nominal exponential growth. To provide a continuous approximation across the $N_{\mathrm{C}}$ values, several polynomial and rational approximations were evaluated using the computed mean operation counts. A rational function with a fifth-order numerator and a third-order denominator was selected as a common model for all analyzed signals. This model achieves a maximum absolute percentage error below 5% for every analyzed signal. The resulting expression is

$$\hat{C}_{\mathrm{MH}}(N_{\mathrm{C}}) = \frac{a_0 + a_1 t + a_2 t^2 + a_3 t^3 + a_4 t^4 + a_5 t^5}{1 + b_1 t + b_2 t^2 + b_3 t^3}, \tag{18}$$

where $t = \frac{N_{\mathrm{C}} - N_{\mathrm{C},0}}{N_{\mathrm{C,max}} - N_{\mathrm{C},0}}$ is the normalized coherent integration length, with $N_{\mathrm{C},0}$ and $N_{\mathrm{C,max}}$ denoting the lower and upper bounds of the approximation range, respectively, as reported in Table 11.

The coefficients were obtained by minimizing the sum of squared relative errors between the approximation and the computed mean operation counts. Table 11 reports the coefficients and fitting ranges, together with the mean absolute percentage error (MAPE) and maximum absolute percentage error (MaxAPE). Both error metrics are evaluated over the integer values of $N_{\mathrm{C}}$ within the specified fitting ranges.

The approximation reproduces the computed mean operation counts with a maximum relative error of 3.66 % for GPS L1C, and below 2 % for the other signal families. The fitted functions also produce positive and monotonically increasing operation counts at every integer $N_C$ within their respective fitting ranges.

*Table 11. Rational approximation of recursive MH arithmetic complexity*

| Signal/family | Full space up to $N_C$ | Approximation range $N_C$ | Coefficients $a_0, a_1, \ldots, a_5$ | Coefficients $b_1, b_2, b_3$ | MAPE | MaxAPE |
| --- | --- | --- | --- | --- | --- | --- |
| GPS L5Q | 4 | 5–20 | 1.8000e+01, 9.2202e+06, 5.8859e+06, 2.0423e+07, −7.4049e+07, 6.6654e+07 | 3.8283e+05, −7.6566e+05, 5.4559e+05 | 0.52 % | 1.51 % |
| Galileo E1C | 5 | 6–25 | 2.6992e+01, −4.7835e+01, 1.2606e+03, −3.7798e+03, 2.1901e+04, 1.2289e+03 | −3.0000e+00, 3.0000e+00, 7.0502e+01 | 0.64 % | 1.86 % |
| Pulsar X1/X5 | 5 | 6–100 | 3.6100e+01, 1.6628e+04, 7.9736e+05, 1.7460e+07, −1.3330e+07, −4.5759e+06 | 3.4028e+02, 4.5154e+03, −4.7779e+03 | 0.18 % | 0.91 % |
| Galileo E5 | 4 | 5–100 | 1.9000e+01, 2.9309e+03, 1.0266e+06, −2.1789e+05, 5.7677e+08, 1.7075e+08 | 2.9248e+02, 3.9392e+03, 1.5852e+05 | 0.15 % | 1.40 % |
| GPS L1C | 8 | 9–100 | 2.6534e+02, 7.3828e+03, 2.4064e+06, −1.3843e+07, 1.2466e+09, 1.4523e+08 | 4.9697e+00, 9.0235e+02, 2.1244e+04 | 0.28 % | 3.66 % |
| BeiDou B1C | 8 | 9–100 | 2.6568e+02, 6.9057e+03, 7.3883e+06, 2.6384e+08, 5.9779e+09, 5.7437e+08 | 4.6183e+01, 1.2034e+04, 1.0042e+05 | 0.09 % | 0.93 % |

The model is intended for rapid complexity estimation within the specified ranges and should not be extrapolated beyond them. Since the coefficients are fitted to the family-mean operation counts, the reported errors do not represent the variability between individual secondary codes. The computed per-code results provided in the companion dataset should be used when an exact operation count is required.

# 6. DISCUSSION

## 6.1. Connection with Gray-code MH and earlier recursive SCC

The proposed method builds on two previous lines of work. Wang et al. (2014) showed that complete unknown-sign hypotheses can be traversed efficiently in Gray order for GPS L1 C/A. Because the unknown navigation-data sequence is treated as unconstrained, that application retains the full exponential hypothesis count. Leclère and Landry (2016) approached the opposite endpoint, $N_C = N_S$, and reduced full secondary-code correlation complexity by recursively computing one phase from previously computed phases.

The present result connects these two endpoints more deeply than a simple switch from MH to SCC. When the nominal binary space becomes larger than the number of secondary-code phases, it is tempting to conclude that MH should simply be abandoned and replaced by SCC. Instead, the deterministic code progressively reshapes the hypothesis graph: impossible nodes disappear, the number of physically realizable hypotheses eventually saturates, and a minimum-change recursion remains useful throughout the intermediate region. The same sign-invariant distance then continues naturally to the full-code endpoint.

This also improves the full-span results reported by Leclère and Landry (2016). Their L5Q recursive result required 177 operations. The earlier derivation did not account for the fact that a secondary-code phase and its complete negative are equivalent after magnitude computation. Applying the sign-invariant Hamming distance lowers the count to 173 operations (19 operations, followed by 18 transitions costing 8 operations each, and one transition costing 10 operations, using Figure 10). The same optimized MH gives 288 operations for E1C (24 operations followed by 24 transitions costing 11 operations each, using Figure 11), while Leclère and Landry (2016) found 312 (24 operations followed by 24 transitions costing 12 operations each). Thus, approaching the problem from partial MH and from full recursive SCC leads to the same recursion once global-sign equivalence is modeled consistently. This agreement is useful because the two methods were originally developed from different viewpoints.

## 6.2. Non-coherent extension

Some of the authors' earlier work on intermediate coherent integration, including Leclère and Landry (2019), considered a subsequent non-coherent MH extension impractical due to the number of possible combinations of coherent correlation results. Indeed, if each coherent block produces $N_{RH}$ correlation results, combining $N_{NC}$ blocks non-coherently would appear to require evaluating $N_{RH}^{N_{NC}}$ combinations.

However, this complexity can be avoided using a simple mathematical property. When all combinations of coherent-block hypotheses are considered, the maximum non-coherent sum over these combinations is exactly equal to the sum of the individual block maxima. This follows from the fact that no combination can produce a sum greater than the sum of the individual maxima, and that this upper bound can always be attained by independently selecting the maximum result from each block.

Consequently, as illustrated in Figure 28, each coherent block can be processed using the proposed recursive MH method, retaining only the maximum magnitude (or squared magnitude) among its $N_{RH}$ correlation results. These maxima are then summed non-coherently to form the final detection statistic. The number of coherent hypothesis evaluations therefore scales as $N_{RH}N_{NC}$, rather than $N_{RH}^{N_{NC}}$, making the non-coherent extension practical without requiring storage of all intermediate correlation results.

## 6.3. Implementation and reproducibility

The arithmetic complexity results consider only the complex vector additions and subtractions required for coherent integration. They exclude the control overhead associated with the recursive traversal. The optimized hypothesis ordering and corresponding transition indices can be determined offline for each secondary code and coherent integration span, then stored in memory or generated during receiver configuration. Consequently, no online combinatorial optimization is required. Although this introduces additional storage and control requirements, each counted arithmetic operation acts on an entire vector of code-delay correlations, potentially containing thousands of elements. The relative impact of this overhead is therefore expected to be limited, although its significance depends on the target receiver architecture.

The complete per-code data are too large to reproduce in the paper. The companion dataset will therefore provide, for every analyzed code and $N_C$, the physically realizable hypotheses, their occurrence counts, the selected traversal, transition-distance distribution, and operation count. Table 4 to Table 6 and Table 8 to Table 10 give representative L5Q examples so that the method can be reproduced directly from the paper without requiring the complete archive.

## 7. CONCLUSION

The nominal $2^{N_C-1}$ hypothesis count of multi-hypothesis coherent integration has led previous research, including some of the authors' earlier work, to interpret MH mainly as a short-span technique. This paper shows that such an interpretation is incorrect when working on pilot channels with deterministic secondary codes. Only sign patterns that occur as secondary-code subsequences are physically realizable. Their number first follows the nominal binary space, then becomes sparse, and finally saturates at the number of secondary-code phases.

Moreover, the computational cost of testing multiple hypotheses can be substantially reduced using recursive evaluation, which reuses previous correlation results. For the full hypothesis space, Gray-code ordering enables successive hypotheses to be evaluated with minimal changes. When restricting the search to physically realizable hypotheses, a direct Gray-code traversal is no longer generally possible, but the same principle can be applied by ordering the hypotheses to reduce the computational cost of transitions between them (i.e. sign-invariant Hamming distance).

This approach enables efficient evaluation of physically realizable hypotheses for arbitrary coherent spans up to $N_C = N_S$, replacing progressively the exponential growth with an approximately linear growth.

For the analyzed codes, the algorithm used provides achievable upper bounds on the minimum operation count, not necessarily the lowest cost. The proposed method achieves arithmetic complexity reductions exceeding 50% relative to direct partial SCC throughout the analyzed coherent integration ranges, including the complete secondary code period for the shorter codes.

From a receiver-design perspective, this approach is particularly attractive for signals with long primary-code periods, such as GPS L1C, BeiDou B1C, and Galileo E1, where useful coherent integration times can be achieved with relatively few primary-code periods. It is also very relevant for higher-power signals, such as Pulsar X1 and X5, for which equivalent or better acquisition sensitivity can be achieved with significantly shorter coherent integration times. In both cases, the ability to efficiently process intermediate coherent spans provides additional flexibility in balancing acquisition sensitivity and computational complexity.

Another important result concerns the extension to non-coherent integration. Maximizing the combined metric over all possible hypothesis combinations is equivalent to selecting the best hypothesis independently within each coherent block before combining the resulting metrics. Consequently, non-coherent integration does not require an exhaustive search over cross-block hypothesis combinations, preserving the computational advantages of the recursive approach.

The proposed method also establishes a connection with earlier recursive approaches to secondary-code correlation. For short coherent integration lengths, it reduces to conventional full-space Gray-code recursion, while at the full-code endpoint, it relates to previous recursive SCC methods. Its main contribution lies between these two limits, where only a subset of the nominal sign patterns is physically realizable. By restricting the search to physically realizable hypotheses and efficiently ordering them, the method substantially reduces the arithmetic complexity of MH acquisition, extending its practical applicability to much longer coherent integration times than the nominal exponential hypothesis count would suggest.

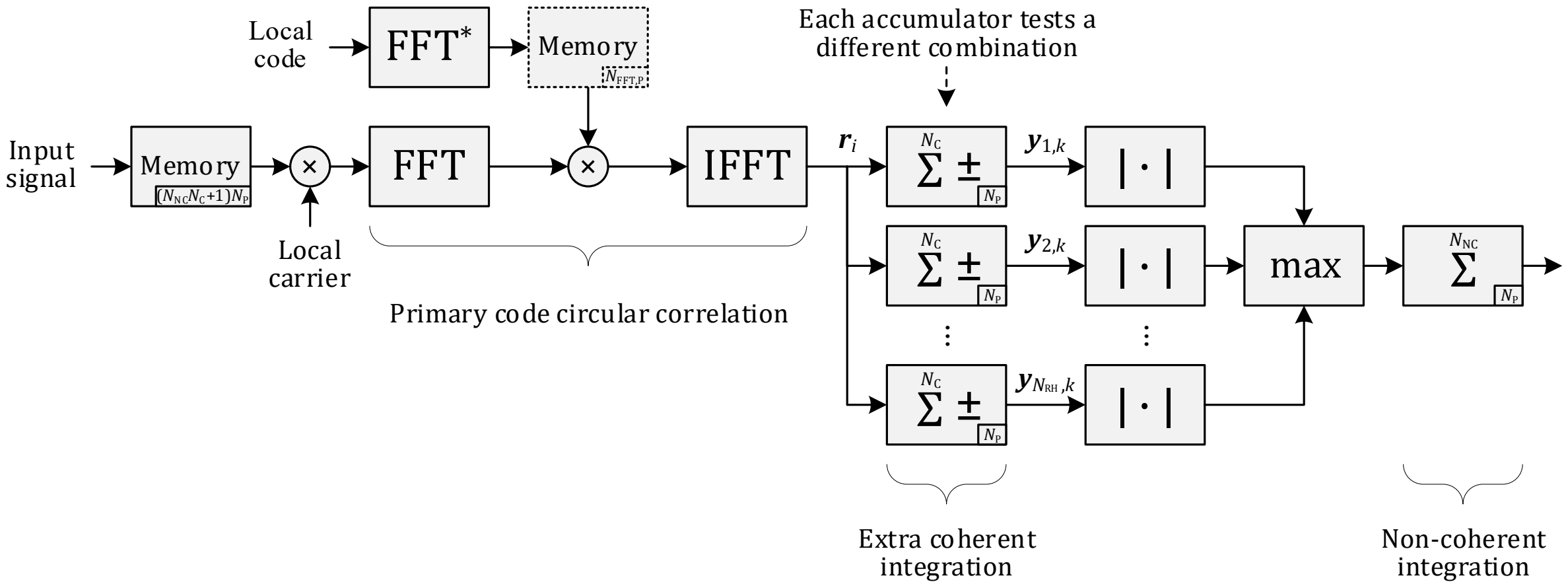

*Figure 28: Acquisition architecture for coherent integration beyond the primary code period with non-coherent integration*

## ACKNOWLEDGMENTS

The authors acknowledge the support of the Canadian Space Agency (CSA) under project 24STDPU43.

## DATA AVAILABILITY

The paper's numerical results and hypothesis orderings are available on Zenodo (DOI: 10.5281/zenodo.24202048).